# QPty: A high-performance software package for efficient and robust electron ptychography

Xingke Fu[a], Pengcheng Li[a], Hongbo Han[a,b], Huaicheng Yuan[a,b], Zhen Chen[a,b,*]

a Beijing National Laboratory for Condensed Matter Physics, Institute of Physics, Chinese Academy of Sciences, Beijing 100190, China.

b School of Physical Sciences, University of Chinese Academy of Sciences, Beijing 100049, China.

* Corresponding author: Zhen Chen; Email: zhen.chen@iphy.ac.cn

## Abstract

Multislice electron ptychography enables atomic-resolution phase-contrast imaging and three-dimensional structural characterization beyond the resolution limits of conventional imaging methods. However, its widespread adoption remains limited by high computational costs, substantial memory requirements, and sensitivity to experimental uncertainties. Here, we introduce QPty, a new CUDA C/C++ software package that implements the least-squares maximum-likelihood ptychographic algorithm, supports mixed-state probes and multislice objects, and incorporates dedicated modules to account for experimental uncertainties. QPty is specifically optimized for computationally demanding multislice reconstructions, with improvements in computational efficiency, convergence, robustness, and accuracy. Benchmarked on consumer-grade graphics processing units (GPUs) using four-dimensional scanning transmission electron microscopy (4D-STEM) datasets, QPty achieves iteration rates 1.6–4.8 times those of PtyRAD and 7.5–44.8 times those of fold_slice, while reducing GPU memory consumption by factors of 1.4–5.9 and 1.5–5.2, respectively. Reconstructions of experimental 4D-STEM data from $PrScO_3$ demonstrate isotropic lateral information transfer down to 20 pm, a depth resolution of 2.0 nm, a precision of 0.4 pm in Pr atomic positions, and a relative precision better than 3% in phase magnitude. To mitigate scan instabilities, QPty incorporates optimized object-gradient and intensity-gradient methods for probe-position correction, with the latter exhibiting greater robustness against severe scan distortions. By combining computational efficiency with quantitative accuracy, QPty enables near-real-time feedback over practical fields of view, resolving point-defect features in approximately 5 s on a single consumer-grade GPU. These capabilities make quantitative multislice electron ptychography more accessible for routine structural characterization in both fundamental research and industrial applications.

# 1 Introduction

Electron ptychography recovers the specimen transmission function from diffraction patterns acquired across overlapping probe positions in four-dimensional scanning transmission electron microscopy (4D-STEM),[1,2] surpassing conventional lens-aberration and aperture-diffraction limits.[3,4] In transmission electron microscopy, most specimens are too thick to be accurately described by a single two-dimensional transmission function under the projection approximation due to the multiple scattering. Multislice electron ptychography (MEP) has recently emerged as a robust and practical approach to accounting for multiple scattering by explicitly modeling electron wave propagation through successive specimen slices.[5,6] MEP also can account for partial coherence,[4,7] and incorporate a range of physical constraints and regularizations.[8] This approach has pushed lateral resolution to the intrinsic thermal-vibration limit and enabled nanometer-scale depth sectioning and three-dimensional (3D) localization of individual dopants.[9–11] At the same time, MEP resolves both light and heavy atoms with picometer precision, even under low electron doses.[12]

These capabilities allow electron ptychography to probe local atomic structures across diverse materials and biological systems. Specifically, its high dose efficiency and light-element sensitivity have enabled atomic-scale quantification of oxygen defects[13,14] and hydrogen ordering,[15,16] and low-dose imaging of beam-sensitive zeolites,[17] metal–organic frameworks,[18] and frozen-hydrated biological macromolecules via cryo-electron ptychography.[19–21] Meanwhile, its picometer precision and 3D imaging capabilities have resolved anion-driven ferroelectricity,[22] domain walls,[23,24] and 3D polar nanodomains in relaxors,[25] as well as the 3D atomic coordinates of amorphous solids.[26] Growing demand for electron ptychography across condensed matter physics, catalysis, chemistry, and structural biology underscores the critical need to accelerate image reconstruction and broaden access to the technique to enable its routine use.

As MEP transitions from demonstrations toward routine microscopy, computational efficiency and experimental robustness have become primary bottlenecks. In related computational imaging fields, dedicated CUDA-accelerated packages, such as RELION[27] and cryoSPARC[28] in single-particle cryo-electron microscopy, as well as SHARP[29] and ssc-cdi[30] in synchrotron X-ray ptychography, have been pivotal in turning compute-intensive reconstructions into high-throughput workflows. MEP imposes even heavier computational and graphics processing unit (GPU) memory demands[31]: high-speed detectors can generate tens to hundreds of gigabytes of 4D-STEM data within a one-day experimental session, whereas multislice reconstruction often requires days to months. Furthermore, because MEP solves a nonconvex inverse problem and retrieves many more unknown functions, practical experimental uncertainties such as low-dose shot noise and severe probe-position distortions from specimen drift and scan-coil delays or instabilities[4,32,33] can destabilize convergence and degrade quantitative fidelity.

Although noniterative methods, such as Wigner distribution deconvolution,[34–37] single-sideband ptychography,[38] and deep-learning predictors,[39,40] enable rapid or live two-dimensional phase recovery, single-slice approximations or training-distribution sensitivity limit their quantitative accuracy in thick, strongly scattering specimens.[41] At present, high-precision reconstruction of thick specimens primarily relies on iterative multislice optimization, based on either the least-squares maximum-likelihood (LSQ-ML) framework[42] or automatic differentiation (AD).[43] Within the current MEP ecosystem, fold_slice[44] implements multislice LSQ-ML in the MATLAB-based PtychoShelves suite,[31] delivering high accuracy but suffering from slow execution and reliance on commercial software. More recently, AD-based packages built on PyTorch or JAX, such as PtyRAD[8] and phaser,[45] have substantially improved reconstruction speed while offering high flexibility and extensibility for algorithm development[46] and practical applications.

Despite their modeling flexibility, general-purpose AD-based frameworks incur substantial GPU memory and runtime overhead, while often requiring empirical learning-rate tuning. In contrast, LSQ-ML computes analytical update step sizes via least-squares fitting,[42] enabling stable convergence and high quantitative fidelity without computation-graph overhead. Meanwhile, as modern AI-assisted software development lowers the barrier to implementing and extending algorithms in low-level GPU code, pairing a native CUDA C/C++ core with flexible Python workflows can fully realize the advantages of LSQ-ML.

Here, we present QPty, a high-performance software package that implements mixed-state multislice LSQ-ML in CUDA C/C++ for efficient and robust electron ptychography. Benchmarked on a single consumer-grade GPU, QPty achieves substantially faster convergence, higher iteration rates, and lower GPU memory consumption than both PtyRAD and fold_slice, while experimental 4D-STEM reconstructions demonstrate deep sub-angstrom resolution, subpicometer atomic-position precision, high phase precision, nanometer-scale depth sectioning, and reliable low-dose imaging of beam-sensitive frameworks. For probe-position refinement, QPty integrates optimized object-gradient[42] and intensity-gradient[47,48] methods, with the latter exhibiting markedly greater robustness against severe scan distortions.

Combining high computational efficiency with quantitative fidelity, QPty reconstructs atomic-resolution phase images over practical fields of view within approximately 5 s, enabling near-real-time experimental feedback. Moreover, its command-line and web-based interfaces support both automated batch processing and interactive analysis.

## 2 Methods

QPty is a high-performance software package for mixed-state multislice electron ptychography based on the LSQ-ML framework. Its core algorithm is implemented in CUDA C/C++, whereas Python scripts handle data preparation, parameter configuration, job execution, and result analysis. As shown in Fig. 1, the workflow comprises model initialization, data preprocessing (Section 2.5), and an iterative reconstruction loop. Each iteration combines forward propagation and model updates (Section 2.1) with physical constraints and regularization (Section 2.2), and optionally includes object-gradient or intensity-gradient probe position correction (Section 2.3). Throughout the loop, batched fast Fourier transforms (FFTs), optimized CUDA kernels, and GPU memory buffer reuse (Section 2.4) accelerate computation and minimize memory usage without compromising fidelity. This design enables near-real-time feedback for small datasets on a consumer-grade GPU. Finally, a command-line interface (CLI) and a graphical user interface (GUI) (Section 2.6) support server-side batch processing and interactive analysis, respectively.

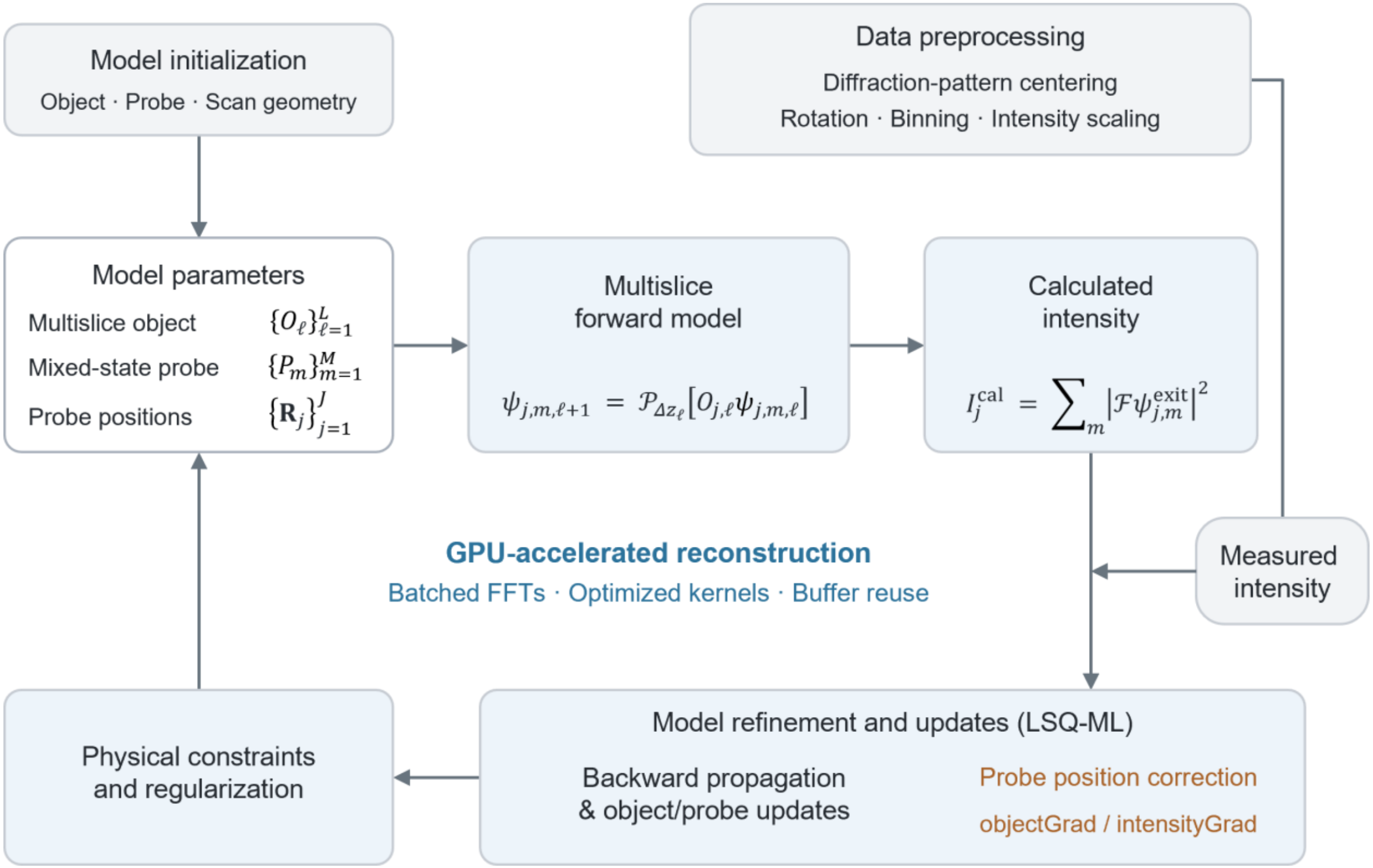

Figure 1. Schematic of the QPty reconstruction model and workflow. Model initialization defines the multislice object $\{O_\ell\}_{\ell=1}^{L}$, mixed-state probe $\{P_m\}_{m=1}^{M}$, and probe positions $\{\mathbf{R}_j\}_{j=1}^{J}$, while data preprocessing prepares the measured diffraction intensity via centering, rotation, binning, and intensity scaling. Each iteration comprises multislice forward propagation, partially coherent probe-mode decomposition, LSQ-ML backward propagation with object and probe updates, along with optional probe position correction (objectGrad or intensityGrad), followed by physical constraints and regularization. These steps are accelerated on the GPU using batched FFTs, optimized kernels, and buffer reuse.

## 2.1 Algorithm Framework

**Model parameters.** QPty combines multislice and mixed-state models to describe multiple scattering within the specimen and partial coherence of the illumination, respectively. The model parameters comprise the object, probe, and probe positions. The specimen is discretized into $L$ slices along the beam-propagation direction.[5,6] The complex transmission function of slice $\ell$ is written as $O_\ell(\mathbf{r}) = A_\ell(\mathbf{r})\exp(i\varphi_\ell(\mathbf{r}))$, where $\mathbf{r}$ denotes the transverse real-space coordinate, and $A_\ell$ and $\varphi_\ell$ denote the transmission amplitude and phase, respectively. To account for partial coherence, the probe is modeled as $M$ mutually incoherent modes, $\{P_m\}_{m=1}^{M}$, which propagate independently through the same object slices and contribute incoherently to the measured diffraction intensity.[4,7]

For the $j$th diffraction pattern ($j = 1, \ldots, J$), the probe position is decomposed as $\mathbf{R}_j = \mathbf{n}_j + \boldsymbol{\delta}_j$, where $\mathbf{n}_j$ and $\boldsymbol{\delta}_j$ denote the integer-pixel and subpixel displacements, respectively. In local probe-window coordinates $\mathbf{r}$, the corresponding object patch is $O_{j,\ell}(\mathbf{r}) = O_{\ell}(\mathbf{r} + \mathbf{n}_j)$. The subpixel displacement is applied to the incident probe at the first slice using the Fourier shift theorem:

$$\psi_{j,m,\ell=1}(\mathbf{r}) = \mathcal{S}_{\boldsymbol{\delta}_j} P_m = \mathcal{F}^{-1}\left[\mathcal{F}[P_m]\exp\left(-2\pi i \mathbf{q} \cdot \boldsymbol{\delta}_j\right)\right] \tag{1}$$

Here, $\mathcal{S}_{\boldsymbol{\delta}_j}$ is the subpixel translation operator, $\mathcal{F}$ and $\mathcal{F}^{-1}$ denote the fast Fourier transform and its inverse, respectively, and $\mathbf{q}$ is the transverse spatial frequency conjugate to the real-space coordinate. Combining integer-pixel window extraction with Fourier subpixel probe shifts enables continuous representation of probe positions while avoiding errors from pixel-grid rounding.[49]

**Forward propagation and intensity calculation.** In the multislice model, the electron wave undergoes alternating modulation by the slice transmission functions and free-space propagation between slices. Starting from the shifted incident probe $\psi_{j,m,\ell=1}(\mathbf{r})$ in Eq. (1), the wave incident on slice $\ell + 1$ is obtained recursively as $\psi_{j,m,\ell+1}(\mathbf{r}) = \mathcal{P}_{\Delta z_\ell}\left[O_{j,\ell}(\mathbf{r})\psi_{j,m,\ell}(\mathbf{r})\right](\ell = 1, \ldots, L-1)$, yielding the specimen exit wave after the final slice:

$$\psi_{j,m}^{\text{exit}}(\mathbf{r}) = O_{j,L}(\mathbf{r})\mathcal{P}_{\Delta z_{L-1}}\left[\cdots O_{j,2}(\mathbf{r})\mathcal{P}_{\Delta z_1}\left[O_{j,1}(\mathbf{r})\psi_{j,m,\ell=1}(\mathbf{r})\right]\right] \tag{2}$$

Here, $\Delta z_\ell$ is the propagation distance from slice $\ell$ to slice $\ell + 1$, and $\mathcal{P}_{\Delta z_\ell}$ is the corresponding interslice propagation operator. Under the paraxial approximation, $\mathcal{P}_{\Delta z_\ell}$ is given by the Fresnel propagator:

$$\mathcal{P}_{\Delta z_\ell}[\psi] = \mathcal{F}^{-1}\{\mathcal{F}[\psi]\exp(-i\pi\lambda\Delta z_\ell|\mathbf{q}|^2)\} \tag{3}$$

Here, $\lambda$ is the electron wavelength.

The exit wave associated with each probe mode of the mixed-state probe is Fourier transformed to the detector plane, and the resulting mode intensities are summed incoherently to represent partially coherent illumination. To reduce the number of probe modes, QPty also implements an effective kernel-convolution approximation to model the linear, shift-invariant detector response with freely adjustable kernel width.[50–52] Both mixed-state probes and detector-plane kernel convolution can be used jointly to model partial coherence. The calculated diffraction intensity is then given by:

$$I_j^{\text{cal}}(\mathbf{q}) = \left[K \otimes \sum_{m=1}^{M}\left|\mathcal{F}\left[\psi_{j,m}^{\text{exit}}\right]\right|^2\right](\mathbf{q}) \tag{4}$$

Here, $\otimes$ denotes two-dimensional convolution, and the effective convolution kernel $K(\mathbf{q})$ is normalized to unit sum. In this work, this convolution operation is referred to as detector-plane blurring.

Backward propagation and model updates. QPty performs multislice reconstruction within the LSQ-ML framework, using the log-likelihood for reciprocal-space optimization and least-squares fitting for model parameter updates in real space.[42] The detector-plane wavefield correction is back-propagated to the specimen exit plane to obtain the wavefront update:

$$\chi_{j,m,L}(\mathbf{r}) = \mathcal{F}^{-1}\left[\left(\sqrt{\frac{I_j^{\mathrm{exp}}}{I_j^{\mathrm{cal}} + \epsilon}} - 1\right)\mathcal{F}\left(\psi_{j,m}^{\mathrm{exit}}(\mathbf{r})\right)\right] \tag{5}$$

Here, $I_j^{\mathrm{exp}}$ and $I_j^{\mathrm{cal}}$ denote the measured and calculated diffraction intensities, respectively, and $\epsilon$ is a small positive constant for numerical stability.

At each slice $\ell$, LSQ-ML seeks step sizes along candidate incident-wave and shared-object update directions. Under a first-order approximation, the least-squares objective at slice $\ell$ is written as:

$$\mathcal{L}_{j,\ell} = \sum\nolimits_{m,\mathbf{r}} \left|\chi_{j,m,\ell}(\mathbf{r}) - \alpha_{j,m}^{P}\Delta\psi_{j,m,\ell}(\mathbf{r})O_{j,\ell}(\mathbf{r}) - \alpha_{j,\ell}^{O}\Delta O_{j,m,\ell}(\mathbf{r})\psi_{j,m,\ell}(\mathbf{r})\right|^2 \tag{6}$$

Here, $\Delta\psi_{j,m,\ell}(\mathbf{r})$ and $\Delta O_{j,m,\ell}(\mathbf{r})$ are the update directions for the incident wave and object, respectively, and $\alpha_{j,m}^{P}$ and $\alpha_{j,\ell}^{O}$ are the corresponding step sizes.

The local incident-wave and object update directions are evaluated for each probe position and mode using the steepest-descent expressions[42]:

$$\Delta\psi_{j,m,\ell}(\mathbf{r}) = \chi_{j,m,\ell}(\mathbf{r})O_{j,\ell}(\mathbf{r})^{*} \tag{7a}$$

$$\Delta O_{j,m,\ell}(\mathbf{r}) = \chi_{j,m,\ell}(\mathbf{r})\psi_{j,m,\ell}(\mathbf{r})^{*} \tag{7b}$$

Here, $*$ denotes complex conjugation, and $O_{j,\ell}$ and $\psi_{j,m,\ell}$ are the local object patch and incident wave in slice $\ell$ for probe position $j$ and mode $m$, respectively. In the multislice model, the local incident-wave update is back-propagated across the interslice distance to obtain the wavefront update for the preceding slice:

$$\chi_{j,m,\ell-1}(\mathbf{r}) = \mathcal{P}_{-\Delta z_{\ell-1}}\left[\Delta\psi_{j,m,\ell}(\mathbf{r})\right], \quad \ell = L, \ldots, 2 \tag{8}$$

Repeating this back-propagation sequentially from slice $\ell = L$ down to $\ell = 1$ yields local object update directions at every slice, while the incident-wave update at the entrance slice provides the local probe update directions.[6]

Because overlapping measurements provide redundant constraints on the shared object and probe, local update directions from different probe positions are combined and normalized. Let $N$ and $N_0$ denote the sets of probe positions in the current batch and the full dataset, respectively, with $N \subseteq N_0$. The normalized batch update directions are given by:

$$\Delta \hat{P}_m(\mathbf{r}) = \frac{\sum_{j \in N} \mathcal{S}_{-\boldsymbol{\delta}_j} \Delta \psi_{j,m,\ell=1}(\mathbf{r})}{\sum_{j \in N_0} \left| O_{j,\ell=1}(\mathbf{r}) \right|^2 + \delta_P} \tag{9a}$$

$$\Delta \hat{O}_\ell(\mathbf{r}) = \frac{\sum_{j \in N} \Delta O_{j,m=1,\ell}\left(\mathbf{r} - \mathbf{n}_j\right)}{\sum_{j \in N_0} \left| \psi_{j,m=1,\ell}(\mathbf{r}) \right|^2 + \delta_O} \tag{9b}$$

Here, $\delta_P$ and $\delta_O$ are positive regularization parameters that stabilize normalization in weakly illuminated regions.

Given these update directions, the probe and object step sizes are estimated from the least-squares objective in Eq. (6). Neglecting the cross term between the probe and object updates yields:

$$\alpha_{j,m}^{P} = \frac{\sum_{\mathbf{r}} \operatorname{Re}\left[ \chi_{j,m,\ell=1}(\mathbf{r}) \left( \Delta \psi_{j,m,\ell=1}(\mathbf{r}) O_{j,\ell=1}(\mathbf{r}) \right)^{*} \right]}{2 \sum_{\mathbf{r}} \left| \Delta \psi_{j,m,\ell=1}(\mathbf{r}) O_{j,\ell=1}(\mathbf{r}) \right|^2 + \gamma} \tag{10a}$$

$$\alpha_{j,\ell}^{O} = \frac{\sum_{\mathbf{r}} \operatorname{Re}\left[ \chi_{j,m=1,\ell}(\mathbf{r}) \left( \Delta O_{j,m=1,\ell}(\mathbf{r}) \psi_{j,m=1,\ell}(\mathbf{r}) \right)^{*} \right]}{2 \sum_{\mathbf{r}} \left| \Delta O_{j,m=1,\ell}(\mathbf{r}) \psi_{j,m=1,\ell}(\mathbf{r}) \right|^2 + \gamma} \tag{10b}$$

Here, $\operatorname{Re}$ denotes the real part, and $\gamma$ is a small positive constant for numerical stability.

The probe modes and object slices are then updated using the normalized batch update directions and effective batch step sizes:

$$P_m^{s+1}(\mathbf{r}) = P_m^{s}(\mathbf{r}) + \alpha_m^{P} \Delta \hat{P}_m(\mathbf{r}) \tag{11a}$$

$$O_\ell^{s+1}(\mathbf{r}) = O_\ell^{s}(\mathbf{r}) + \alpha_\ell^{O} \Delta \hat{O}_\ell(\mathbf{r}) \tag{11b}$$

Here, $s$ indexes batch updates, and $\alpha_m^{P}$ and $\alpha_\ell^{O}$ are the effective step sizes for probe mode $m$ and slice $\ell$. The updated probe and object are used in forward propagation for subsequent batches, and one full iteration is completed once all probe positions in $N_0$ have been processed. Probe position correction is described in Section 2.3.

## 2.2 Physical Constraints and Regularization

In practice, ptychographic reconstruction is a nonconvex phase-retrieval problem. Nonconvexity arises from multiplicative coupling between the object slices and probe, together with unknown probe positions.[47,53] Meanwhile, measurement noise and model mismatch prevent any single set of parameters from satisfying all diffraction-intensity constraints.[54] Physical constraints and regularization incorporate prior knowledge to stabilize reconstruction, suppress noise amplification, and guide convergence toward physically consistent solutions. QPty implements the following constraints and regularization methods:

(1) **Fourier-space depth regularization (**$k_z$ filter). Limited depth-information transfer along the beam direction, particularly at low transverse spatial frequencies, makes contributions from different slices difficult to separate.[9,10,55] The $k_z$ filter attenuates poorly constrained axial components using a Fourier-space weighting that depends on both axial and transverse frequencies, thereby stabilizing multislice reconstruction.[9,31] Nevertheless, excessive filtering can reduce genuine depth resolution.[8] In practice, the filter strength must therefore balance convergence stability against depth resolution.

(2) **Real-space depth regularization (**$r_z$ **filter).** Like the $k_z$ filter, the $r_z$ filter suppresses unstable interslice variations, but does so via one-dimensional Gaussian smoothing directly along the depth direction.[8] Nonperiodic boundary treatment avoids wrap-around artifacts caused by unphysical coupling between the first and last slices. The Gaussian kernel width governs the trade-off between reconstruction stability and preserving genuine depth variations.

(3) **Orthogonalization of mixed-state probes**. Probe orthogonalization decomposes the reconstructed illumination into mutually orthogonal coherent modes to resolve mode-mixing ambiguity while preserving the calculated diffraction intensities.[4,56]

(4) **Object amplitude constraint.** By clamping the transmission amplitude of each object slice to a prescribed interval $[A_{\min}, A_{\max}]$ while preserving its phase, this constraint suppresses unphysical amplitude divergence across slices to stabilize multislice reconstruction.[45]

(5) **Complex constraint**. For a homogeneous material under the projection approximation, the logarithm of transmission amplitude scales proportionally with phase.[52,57] QPty optionally applies this amplitude–phase coupling slice by slice as an approximate prior to stabilize multislice reconstruction.

(6) **Phase unwrapping**. Because the principal phase lies in $(-\pi, \pi]$, apparent $2\pi$ jumps disrupt phase-gradient calculations and subsequent analysis; phase unwrapping recovers a continuous two-dimensional phase distribution from local phase differences.[58]

(7) **Phase deramping**. Joint object–probe reconstruction exhibits a linear phase ambiguity arising from compensating phase ramps in the object and probe.[59] Phase deramping removes a linear phase background fitted over the valid reconstruction region to suppress this ambiguity and provide a consistent reference for quantitative phase analysis.[4,45]

## 2.3 Probe Position Correction

Probe position errors cause a mismatch between the forward model and measured diffraction patterns, degrading object and probe recovery and introducing reconstruction artifacts. QPty integrates two position correction methods: the object-gradient method (objectGrad)[42] and the intensity-gradient method (intensityGrad).[47,48]

**Object-gradient method.** The wavefield change caused by a small position error can be approximated using the spatial gradient of the object or probe. Within LSQ-ML, QPty applies the object-gradient approximation at a selected reference slice $\ell$ using the primary probe mode ($m = 1$). For a small lateral probe offset $\Delta \mathbf{R}_j = (\Delta X_j, \Delta Y_j)$, the shifted object patch is approximated by a first-order Taylor expansion:

$$O_{j,\ell}\left(\mathbf{r} + \Delta \mathbf{R}_j\right) \approx O_{j,\ell}(\mathbf{r}) + \Delta X_j \frac{\partial O_{j,\ell}(\mathbf{r})}{\partial x} + \Delta Y_j \frac{\partial O_{j,\ell}(\mathbf{r})}{\partial y} \tag{12}$$

The object gradient is evaluated by Fourier differentiation, with $q_a$ denoting the spatial frequency along direction $a$:

$$\frac{\partial O_{j,\ell}(\mathbf{r})}{\partial a} = \mathcal{F}^{-1}\left[2\pi i q_a \mathcal{F}\left[O_{j,\ell}(\mathbf{r})\right]\right], a \in \{x, y\} \tag{13}$$

These object gradients serve as additional update directions, and their products with the incident wave describe the corresponding first-order wavefield perturbations. Under the diagonal approximation, minimizing a least-squares objective analogous to Eq. (6) yields the two lateral position corrections independently:

$$\Delta R_{j,a} = \frac{\sum_{\mathbf{r}} \mathrm{Re}\left[\chi_{j,m=1,\ell}(\mathbf{r})\left(\psi_{j,m=1,\ell}(\mathbf{r})\frac{\partial O_{j,\ell}(\mathbf{r})}{\partial a}\right)^{*}\right]}{\sum_{\mathbf{r}}\left|\psi_{j,m=1,\ell}(\mathbf{r})\frac{\partial O_{j,\ell}(\mathbf{r})}{\partial a}\right|^{2}+\gamma}, a \in \{x, y\} \tag{14}$$

Here, $\Delta R_{j,x}$ and $\Delta R_{j,y}$ correspond to $\Delta X_j$ and $\Delta Y_j$, respectively.

Intensity-gradient method. Extending the intensity-gradient formulation[47,48] to the mixed-state multislice model, QPty estimates position corrections from the dependence of the total calculated diffraction intensity on probe position. Writing $\mathbf{R}_j = (X_j, Y_j)$, the calculated intensity for the current object and probe estimates is approximated by a first-order Taylor expansion about the current probe position:

$$I_j^{\mathrm{cal}}\left(\mathbf{q}; \mathbf{R}_j + \Delta \mathbf{R}_j\right) \approx I_j^{\mathrm{cal}}\left(\mathbf{q}; \mathbf{R}_j\right) + \Delta X_j \frac{\partial I_j^{\mathrm{cal}}}{\partial X_j} + \Delta Y_j \frac{\partial I_j^{\mathrm{cal}}}{\partial Y_j} \tag{15}$$

With $R_{j,x} = X_j$ and $R_{j,y} = Y_j$, the directional intensity derivatives with respect to probe position are approximated by forward finite differences between the calculated intensities at the current and slightly displaced positions:

$$\frac{\partial I_j^{\mathrm{cal}}}{\partial R_{j,a}} \approx \frac{I_j^{\mathrm{cal}}\left(\mathbf{q}; \mathbf{R}_j + h\mathbf{e}_a\right) - I_j^{\mathrm{cal}}\left(\mathbf{q}; \mathbf{R}_j\right)}{h}, a \in \{x, y\} \tag{16}$$

Here, $h$ is the finite-difference step size and $\mathbf{e}_a$ is the unit vector along direction $a$. The two lateral position corrections, $(\Delta X_j, \Delta Y_j)$, are estimated jointly by minimizing the following least-squares objective:

$$\mathcal{L}_j^{\mathrm{pos}}\left(\Delta X_j, \Delta Y_j\right) = \sum_{\mathbf{q}} \left| I_j^{\mathrm{exp}}(\mathbf{q}) - I_j^{\mathrm{cal}}(\mathbf{q}) - \Delta X_j \frac{\partial I_j^{\mathrm{cal}}}{\partial X_j} - \Delta Y_j \frac{\partial I_j^{\mathrm{cal}}}{\partial Y_j} \right|^2 \tag{17}$$

Both methods update the probe positions for the next iteration as:

$$\mathbf{R}_j^{(k+1)} = \mathbf{R}_j^{(k)} + \beta \Delta \mathbf{R}_j \tag{18}$$

Here, $k$ is the iteration index, and $\beta$ controls the update step size.

Both methods estimate position corrections via first-order linearization and least-squares fitting, but differ fundamentally in how position errors are coupled to the diffraction measurements. Specifically, the objectGrad method estimates position updates in real space from local object gradients at a single reference slice. In contrast, the intensityGrad method estimates position updates in reciprocal space by fitting the diffraction-intensity residual using the full multislice forward model. Consequently, the intensityGrad method demonstrated substantially greater robustness under the large scan distortions tested in this study (Section 3.4).

## 2.4 GPU-Accelerated Implementation

Multislice electron ptychography has substantial computational and memory demands.[8,31] The core algorithm in QPty is implemented in CUDA C/C++ with no dependence on commercial software such as MATLAB. Unlike high-level frameworks such as PyTorch and JAX, this native implementation provides direct control over GPU execution and memory management, enabling low-level optimizations tailored to multislice reconstruction.

QPty optimizes kernel execution, data transfer, and memory management to maximize throughput while minimizing GPU memory footprints. Specifically, it evaluates wavefield propagation via batched FFTs and subdivides large scan batches into smaller sub-batches. Each sub-batch completes a full multislice pass to promote L2 cache reuse across successive slices. Kernel fusion further combines compatible object-transmission and FFT operations, retaining intermediate data in on-chip shared memory to reduce GPU global-memory traffic. In addition, recurring kernel sequences are captured and replayed with CUDA Graphs, minimizing kernel-launch overhead across iterations.

To keep GPU memory footprints low for large 4D-STEM datasets, QPty streams diffraction patterns to the GPU in batches rather than loading the entire dataset into device memory. Asynchronous CUDA streams overlap these host-to-device transfers with GPU computation, effectively hiding transfer latency (Fig. S1). Moreover, preallocated workspace buffers are reused across iterations to eliminate repeated allocation and deallocation overhead.

## 2.5 Data Preparation and Postprocessing

QPty natively supports diverse 4D-STEM data formats, including ARINA HDF5, EMPAD RAW, and K3 DM4, as well as standard HDF5 and MATLAB (MAT) files, and is readily extensible to other formats. Preprocessing options include scan-region selection, diffraction-pattern centering, rotation, binning, padding, and intensity scaling. Model parameters can be initialized from defaults or user-provided priors, such as initial object and probe models, probe positions, and affine transformation parameters (scale, asymmetry, shear, and rotation) for the scan grid.

Reconstruction outputs primarily include the reconstructed object, probe modes, probe positions, convergence error history, and affine transformation parameters. To prepare the reconstructed results for quantitative phase analysis, postprocessing crops the object to the valid scan region and applies phase unwrapping and phase ramping removal (Section 2.2). In addition, it performs subpixel interslice registration to compensate for lateral shifts arising from specimen tilt or residual misalignment.

## 2.6 Reconstruction Interfaces and Workflow

To support both automated processing and interactive microscopy workflows, QPty provides a command-line interface (CLI) and a web-based graphical user interface (GUI, Fig. 2). Through the CLI, reconstruction parameters are defined in Python scripts, supporting high-throughput batch processing and cluster job scheduling. The CLI can also be integrated with external tools for hyperparameter optimization as well as AI-assisted workflows for automated configuration, execution, and analysis.

For interactive use, the GUI provides reusable parameter presets, GPU monitoring, and live visualization of phase images, probe modes, Fourier error, and scan-grid affine parameters. This GUI lowers the barrier for new users and microscope operators. Combined with high reconstruction speed and fidelity, the GUI can provide near-real-time feedback during experiments, allowing users to assess data and specimen quality and adjust subsequent acquisition settings (Section 3.5).

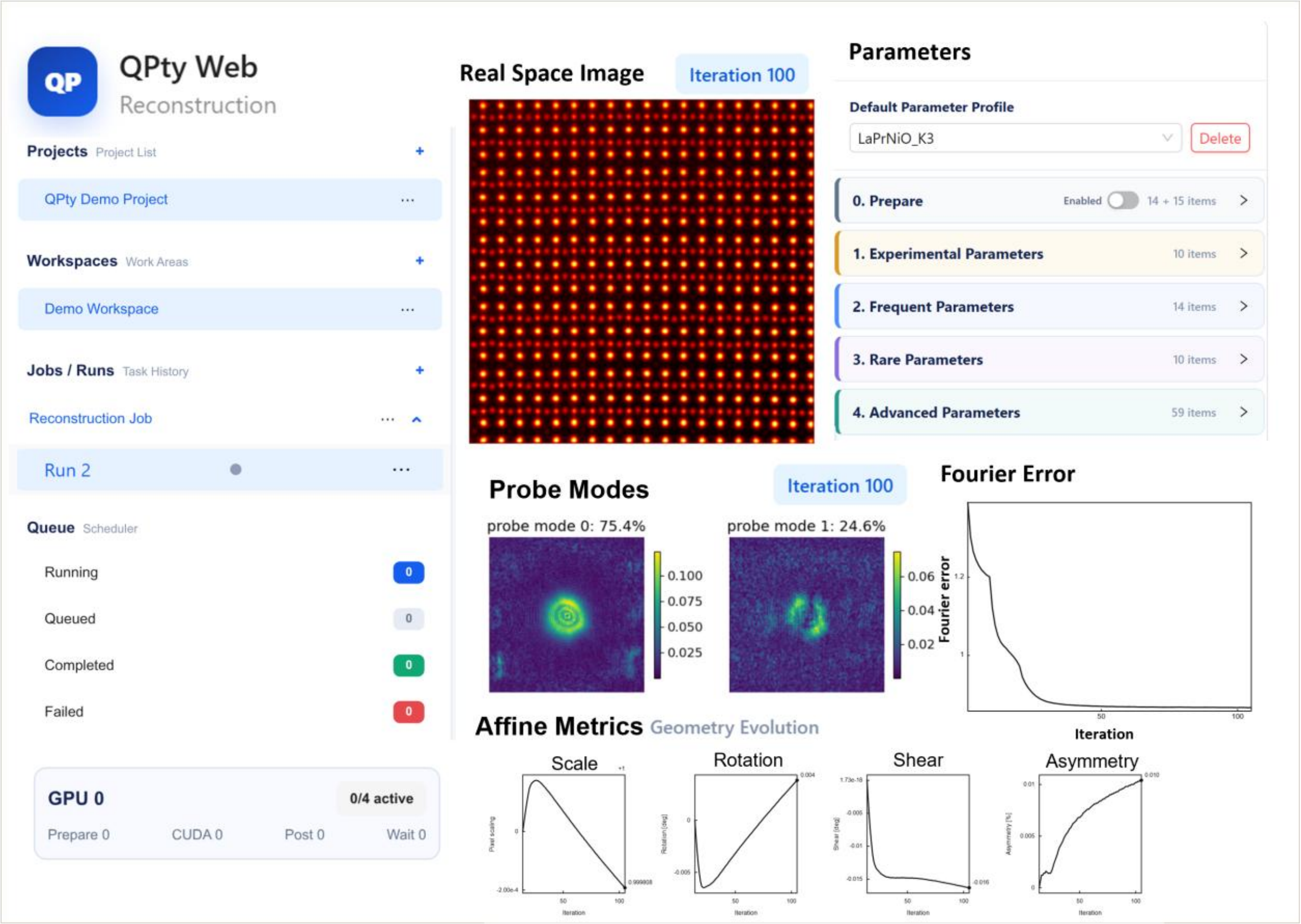

Figure 2. Web-based graphical user interface (QPty Web) for interactive reconstruction and real-time monitoring. The left sidebar manages projects, workspaces, job histories, task queues, and GPU status. The right-hand configuration panel provides reusable parameter profiles and parameter groups ranging from preprocessing and experimental settings to advanced options. The central and lower panels display the live real-space phase image, probe modes, Fourier error, and affine transformation parameters (scale, rotation, shear, and asymmetry).

## 3 Results

Simulated and experimental 4D-STEM datasets were used to benchmark the reconstruction efficiency of QPty against widely used publicly available packages and assess its imaging quality and measurement precision. We also evaluated its robustness under large scan distortions and demonstrated near-real-time experimental feedback.

### 3.1 Reconstruction Convergence and Efficiency

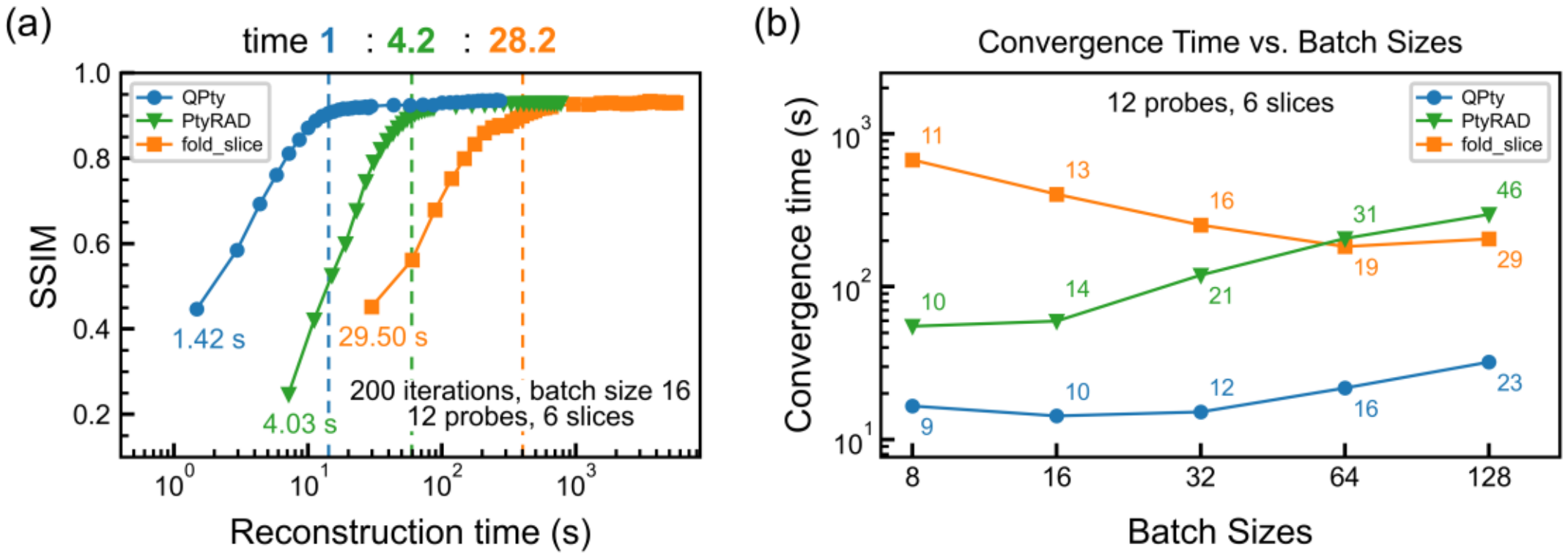

Figure 3. Reconstruction convergence and efficiency of QPty, PtyRAD (v0.1.0b13), and fold_slice. Tests used the simulated twisted-bilayer $WSe_2$ dataset,[8] with 12 probe modes and 6 object slices on an NVIDIA RTX 4090 GPU. (a) SSIM between the reconstructed and ground-truth phase images versus reconstruction time for a batch size of 16 over 200 iterations. Colored labels indicate mean iteration times; dashed lines indicate the corresponding convergence times. (b) Convergence time versus batch size, with numerical labels indicating the number of iterations required to reach the convergence criterion. Convergence time is defined as the earliest time at which three consecutive evaluations reach within the threshold of 3% of the mean SSIM of the final 40 evaluations. Timings include iterative reconstruction only and exclude initialization and data loading.

To assess reconstruction quality and convergence efficiency, QPty was compared with PtyRAD (v0.1.0b13 version, with the acceleration option ‘compiler_configs’ enabled) and fold_slice, two widely used publicly available packages for MEP. Specifically, fold_slice implements multislice LSQ-ML reconstruction in MATLAB,[9,31,44] whereas PtyRAD uses Python/PyTorch and automatic differentiation to optimize model parameters.[8] All three packages reconstructed the simulated twisted-bilayer $WSe_2$ dataset[8] on the same NVIDIA RTX 4090 GPU, using 12 probe modes and 6 object slices. Reconstruction quality was assessed using the structural similarity index measure (SSIM) between the reconstructed and ground-truth phase images, with values closer to 1 indicating greater similarity.[60]

With a batch size of 16 over 200 iterations, the three packages reached similar final SSIM values, but QPty met the convergence criterion (defined in Fig. 3) in substantially less time (Fig. 3a). The mean iteration times over the full run were 1.42, 4.03, and 29.50 s for QPty, PtyRAD, and fold_slice, respectively. The convergence criterion was reached after 10, 14, and 13 iterations, corresponding to convergence times of 14.2, 59.4, and 402.1 s with a ratio of approximately 1:4.2:28.2. Both the shorter iteration time and the smaller number of iterations contributed to faster convergence with QPty.

Figure 3b compares the convergence time and the required number of iterations across batch sizes from 8 to 128 (corresponding SSIM–time curves are shown in Fig. S2). For all three packages, smaller batch sizes reduced the number of iterations needed to meet the criterion, because model parameters were updated more frequently within each iteration. However, total convergence time reflects a trade-off between the number of iterations and the time per iteration. For QPty and PtyRAD, smaller batch sizes generally yield shorter total convergence times. In contrast, for fold_slice, a longer time per iteration at small batch sizes outweighed the reduction in the number of iterations, shifting its shortest convergence time to a batch size of 64. Across the entire tested range, QPty consistently converged in the shortest time.

## 3.2 Computational Performance Benchmarking

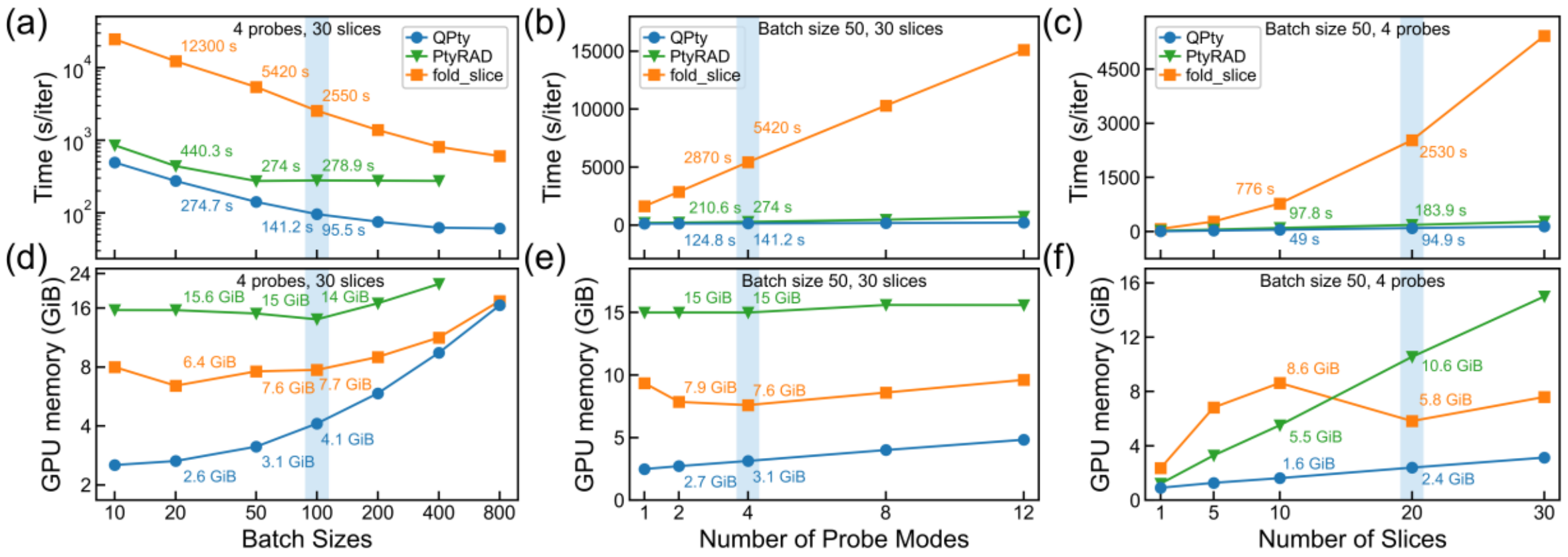

Figure 4. Computational performance of QPty, PtyRAD (v0.1.0b13), and fold_slice. Tests were performed on an NVIDIA RTX 4090 GPU using a 4D-STEM dataset comprising 600 × 600 diffraction patterns, each with 128 × 128 pixels. Iteration time (top row) and GPU memory footprint (bottom row) are shown as functions of (a, d) batch size, (b, e) number of probe modes, and (c, f) number of object slices. Unless varied, the reconstruction settings were 4 probe modes, 30 object slices, and a batch size of 50. The vertical shaded regions indicate representative settings commonly used in experiments (batch size of 50–100, 4 probe modes, and 20–30 object slices). Data points for PtyRAD at a batch size of 800 are omitted because memory usage exceeded the 24 GiB capacity of the RTX 4090 GPU.

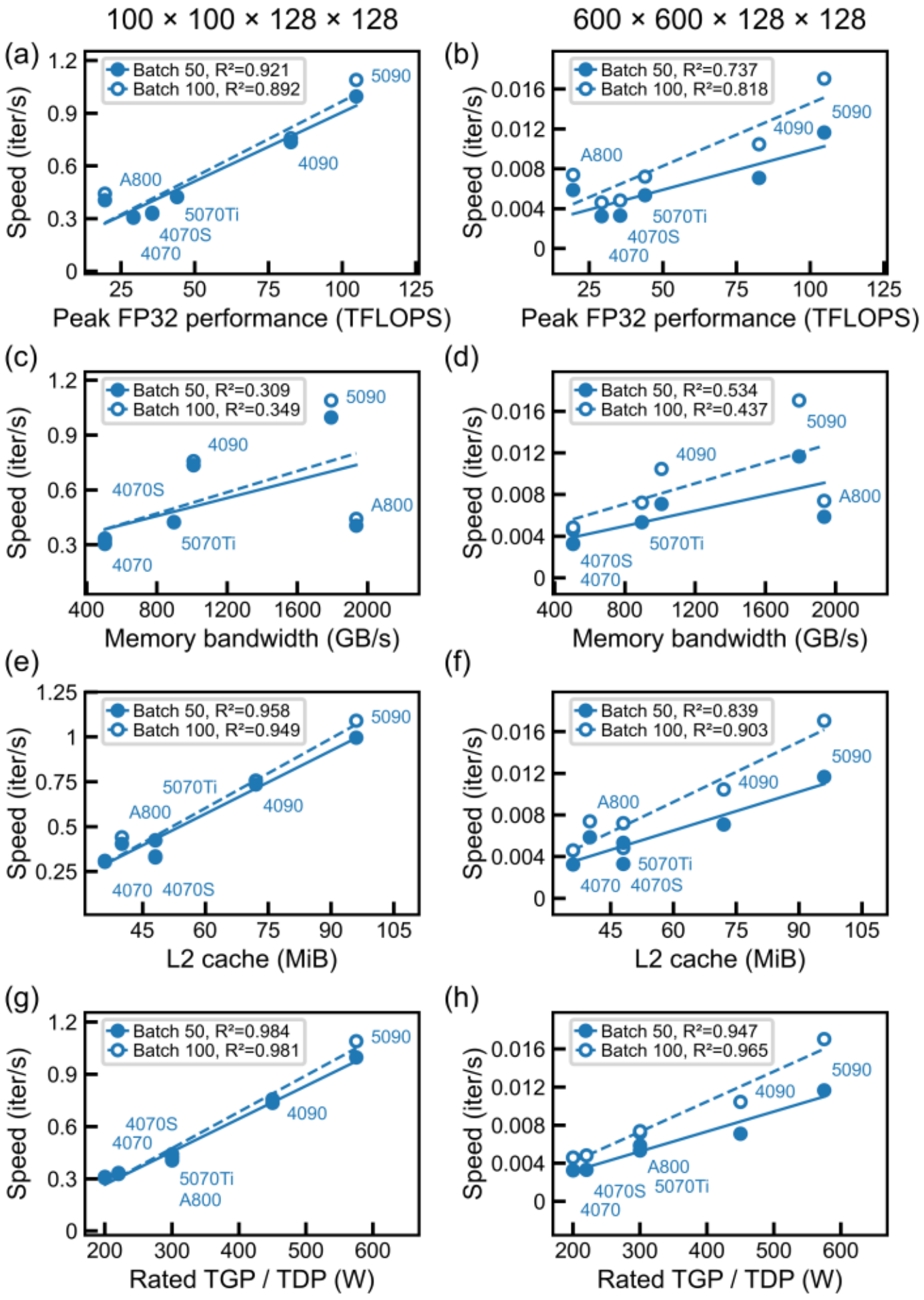

Figure 5. Correlations between QPty reconstruction speed and GPU hardware specifications. Tests used datasets comprising 100 × 100 (left column) and 600 × 600 (right column) diffraction patterns, each with 128 × 128 pixels, with 4 probe modes and 30 object slices. Reconstruction speed (iterations per second) is plotted against (a, b) peak single-precision (FP32) CUDA-core performance, (c, d) memory bandwidth, (e, f) L2 cache capacity, and (g, h) rated total graphics power (TGP) or thermal design power (TDP). Filled and open markers represent batch sizes of 50 and 100, respectively. Solid and dashed lines show the corresponding linear fits, with coefficients of determination $R^2$ shown in the legends.

The iteration time and GPU memory footprint of QPty, PtyRAD, and fold_slice were compared on the same NVIDIA RTX 4090 GPU. The datasets contained 100 × 100, 200 × 200, 400 × 400, and 600 × 600 diffraction patterns, each with 128 × 128 pixels. The tests covered parameter ranges commonly used in multislice reconstruction, with a baseline configuration of 4 probe modes, 30 object slices, and a batch size of 50. Each parameter was varied individually while holding the remaining settings at their baseline values.

Figure 4 presents the results for the dataset containing 600 × 600 diffraction patterns, covering a 30 × 30 $nm^2$ field of view; results for the 100 × 100, 200 × 200, and 400 × 400 datasets are provided in Figs. S3–S5. Across the tested range, the iteration time of QPty decreased with increasing batch size before gradually leveling off, reaching saturation earlier for smaller datasets (Figs. S3–S5). This trend stems from improved GPU occupancy and data reuse enabled by batched FFTs and sub-batch processing (Section 2.4). Accordingly, QPty sustained ~99% streaming multiprocessor (SM) and high global memory bandwidth (GMBW) utilization across dataset sizes (Figs. S3–S6). At the representative experimental batch size of 100 (shaded region in Fig. 4a, d), QPty required 95.5 s per iteration, compared with 278.9 s for PtyRAD and 2,550 s for fold_slice, yielding approximately 2.9-fold and 26.7-fold speedups, respectively (Fig. 4a). In terms of memory usage, the GPU memory footprint of QPty scaled approximately linearly with batch size. At a batch size of 100, QPty required only 4.1 GiB of GPU memory, compared with 14.0 GiB for PtyRAD and 7.7 GiB for fold_slice (Fig. 4d). In general, QPty reduces the GPU memory consumption by factors of 1.4–5.9 and 1.5–5.2, compared with PtyRAD and fold_slice, respectively. These results show that QPty supports large-scale multislice reconstruction on a single consumer-grade GPU with short iteration times and a low memory footprint.

As the number of probe modes or object slices increased, both the iteration time (Fig. 4b, c) and GPU memory footprint (Fig. 4e, f) of QPty also scaled approximately linearly, remaining consistently lower than those of PtyRAD and fold_slice across all tested configurations. Similar trends were observed for datasets of different sizes (Figs. S3–S5), indicating that the speed and memory advantages of QPty were maintained as model complexity increased.

To evaluate hardware scaling, QPty was benchmarked across six types of GPUs spanning three architectures (Ampere, Ada Lovelace, and Blackwell) using the $100 \times 100$ and $600 \times 600$ datasets at batch sizes of 50 and 100 (Fig. 5). For the smaller dataset, reconstruction speed (iterations per second) correlated strongly with peak single-precision (FP32) CUDA-core performance ($R^2$ = 0.892–0.921; Fig. 5a), but showed only a weak correlation with memory bandwidth ($R^2$ = 0.309–0.349; Fig. 5c). For the larger dataset, the correlation with peak FP32 performance moderated ($R^2$ = 0.737–0.818; Fig. 5b), whereas that with memory bandwidth strengthened ($R^2$ = 0.437–0.534; Fig. 5d), consistent with the increased GMBW saturation observed on larger scans (Fig. S6). Notably, although the server-grade A800 has lower peak FP32 throughput, it outperformed the RTX 4070, particularly on the larger dataset, owing to the nearly fourfold higher bandwidth of High Bandwidth Memory 2 Extended (HBM2e). Across both dataset sizes, reconstruction speed correlated most strongly with L2 cache capacity ($R^2$ = 0.839–0.958; Fig. 5e, f) and rated total graphics power or thermal design power (TGP/TDP, $R^2$ = 0.947–0.984; Fig. 5g, h). These correlations highlight the effectiveness of cache-friendly sub-batch processing in QPty (Section 2.4) and reflect the combined scaling of compute capacity, on-chip cache, and memory hierarchy across GPUs. In addition to these specifications, reconstruction performance may also be influenced by GPU architecture and host system configuration (desktop versus server platforms). This behavior contrasts with hardware benchmarks of PtyRAD, where reconstruction speed scaled nearly linearly with GPU memory bandwidth and was weakly sensitive to peak FP32 throughput,[8] underscoring the reduced off-chip memory traffic in QPty. Extrapolating from these hardware-scaling trends, newer server-grade GPUs such as the NVIDIA H200 and B200, which combine higher FP32 throughput and larger L2 caches with HBM3e memory, are estimated to deliver approximately 2–4-fold speedups over the A800. These gains should be particularly pronounced for large-scale, bandwidth-intensive datasets, where off-chip memory bandwidth and capacity become increasingly critical, enabling faster single-GPU reconstructions across much larger fields of view.

## 3.3 Experimental Validation and Quantitative Analysis

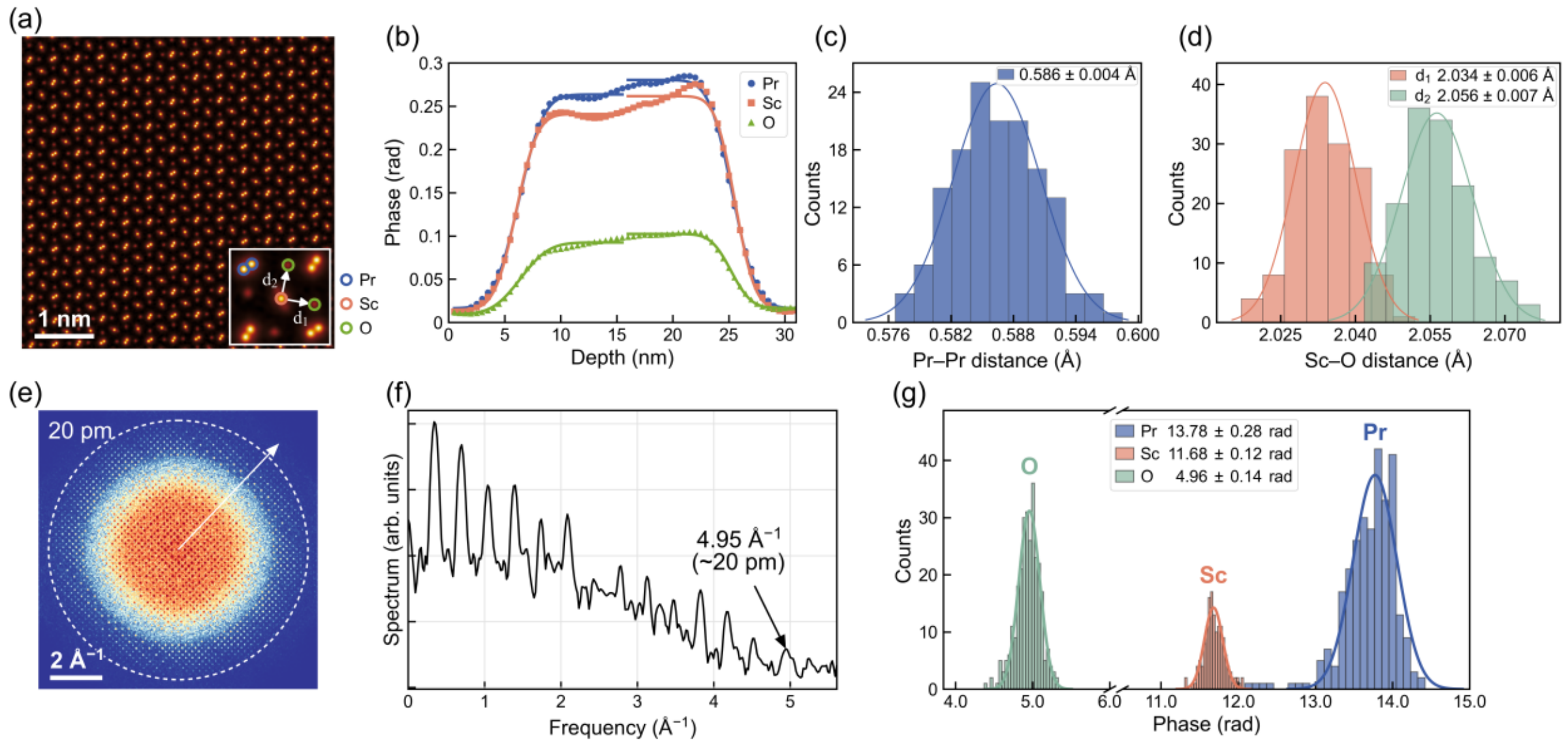

Figure 6. Atomic-resolution imaging and quantitative analysis of $PrScO_3$ from experimental 4D-STEM data using QPty. (a) Projected phase image of $PrScO_3$, with the magnified inset labeling the Pr, Sc, and O atomic columns and the two distinct Sc–O distances ($d_1$ and $d_2$). (b) Phase depth profiles and error-function fits for Pr, Sc, and O atomic columns (top-surface FW80M: 2.3, 2.0, and 2.7 nm, respectively). (c) Histogram of projected Pr–Pr distances (0.586 ± 0.004 Å). (d) Histograms of two distinct projected Sc–O distances, $d_1$ (2.034 ± 0.006 Å) and $d_2$ (2.056 ± 0.007 Å). (e) FFT intensity of the projected phase image. (f) Power spectrum along the arrow in (e), showing information transfer to approximately 20 pm (4.95 Å$^{-1}$). (g) Total projected atomic-column phase distributions for Pr (13.78 ± 0.28 rad), Sc (11.68 ± 0.12 rad),

and O ($4.96 \pm 0.14$ rad). Values in (c), (d), and (g) are reported as mean ± standard deviation from Gaussian fits.

Table 1. Comparison of $PrScO_3$ reconstruction metrics obtained with QPty and those reported in the original study.[9]

| Metric | QPty | Chen et al. (2021)[9] |
| --- | --- | --- |
| Information transfer (pm) | 20 | 23 |
| Depth resolution at Pr (nm) | 2.3 | 3.9 |
| Depth resolution at Sc (nm) | 2.0 | 3.5 |
| Depth resolution at O (nm) | 2.7 | 4.2 |
| Pr–Pr distance precision (pm) | 0.4 | 0.7 |
| Sc–O distance precision ($d_1$ / $d_2$, pm) | 0.6 / 0.7 | 1.5 / 1.3 |
| Phase precision of Pr | 2.03% | – |
| Phase precision of Sc | 1.03% | – |
| Phase precision of O | 2.82% | – |

*Note.* Atomic-position precision is defined as the standard deviation, and phase precision is defined as the relative standard deviation (standard deviation/mean), both obtained from Gaussian fits. Depth resolutions correspond to the conservative top-surface FW80M values (1.33 of standard deviation); results for both top and bottom surfaces are listed in Table S1.

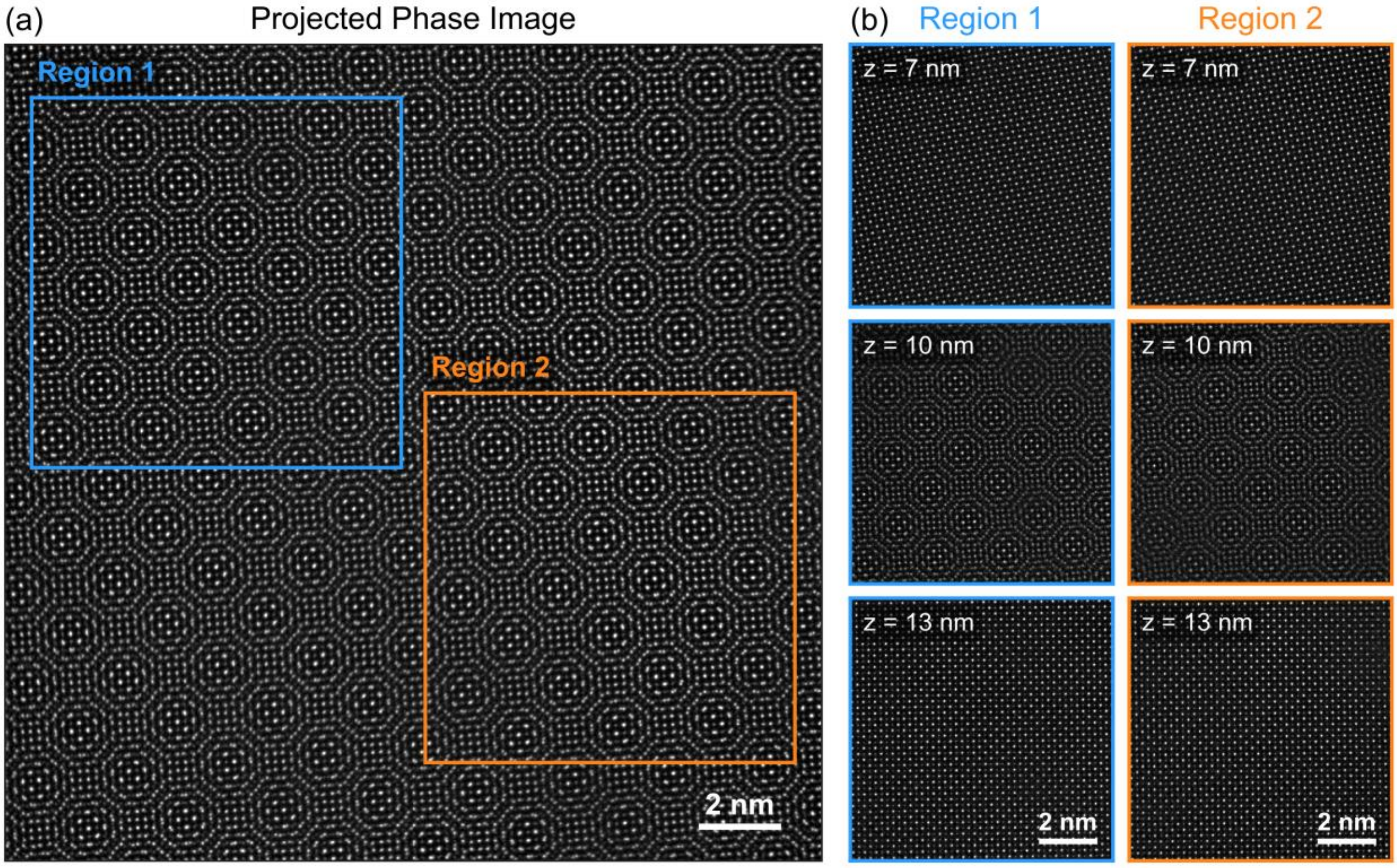

Figure 7. Depth-resolved phase imaging of a freestanding twisted $SrTiO_3$ bilayer from experimental 4D-STEM data using QPty. (a) Projected phase image across an approximately $20 \times 20$ $nm^2$ field of view, showing the moiré superlattice formed by two [001]-oriented $SrTiO_3$ membranes twisted by approximately $9.58° \pm 0.06°$, with two $9.0 \times 9.0$ $nm^2$ subregions marked as Region 1 (blue) and Region 2 (orange). (b) Depth-resolved phase slices of Region 1 and Region 2 at relative depths of $z = 7$ nm (upper membrane), $z = 10$ nm (buried interface), and $z = 13$ nm (lower membrane).

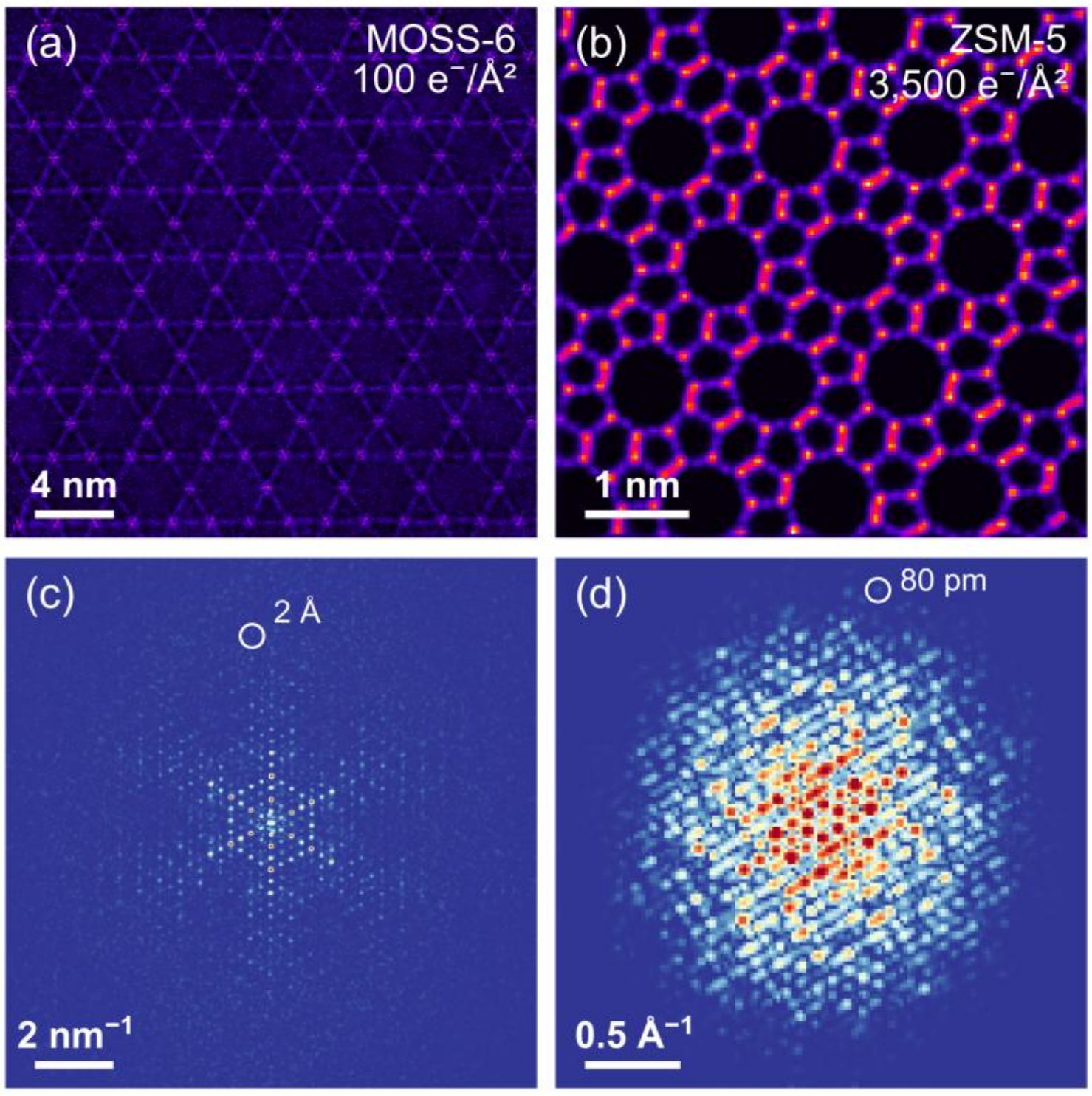

Figure 8. Low-dose imaging of beam-sensitive materials using QPty. (a, b) Projected phase images of the metal–organic framework MOSS-6 and zeolite ZSM-5 at electron doses of approximately 100 and 3,500 $e^-/Å^2$, respectively. (c, d) Corresponding FFT power spectra, showing information transfer to approximately 2 Å and 80 pm, respectively. Raw data for (a) and (b) were adopted from Ref. [18] and Ref. [17], respectively.

Publicly available experimental 4D-STEM datasets were used to further assess the imaging quality, measurement precision, three-dimensional depth-sectioning capability, and low-dose performance of QPty. First, QPty was applied to the experimental $PrScO_3$ dataset,[9] which originally demonstrated atomic-resolution imaging approaching the thermal-vibration limit using MEP. The projected phase image reconstructed with QPty is shown in Fig. 6a, with information transfer reaching approximately 20 pm (Fig. 6e, f). Depth resolution was estimated from error-function fits to the phase depth profiles at the top and bottom specimen surfaces (Fig. 6b). Using the larger (top-surface) values as conservative estimates, the resulting full widths at 80% of the maximum (FW80M) were approximately 2.3, 2.0, and 2.7 nm for Pr, Sc, and O atomic columns, respectively (values for both surfaces are listed in Table S1). Both lateral information transfer and depth resolution improved over the published results for the same dataset (Table 1).

Quantitative analysis further demonstrated high precision in atomic position and phase measurements. The measured projected Pr–Pr distance was 58.6 ± 0.4 pm, and the two distinct Sc–O distances were $d_1$ = 203.4 ± 0.6 pm and $d_2$ = 205.6 ± 0.7 pm (Fig. 6c, d). The measurements achieved subpicometer precision even for light oxygen columns, roughly doubling the precision of previously published benchmarks (Table 1). The phase distributions also showed low relative standard deviations of 2.03%, 1.03%, and 2.82% for Pr, Sc, and O, respectively (Fig. 6g), indicating high phase precision suitable for quantitative elemental analysis. Because both reconstructions were performed on the same raw diffraction dataset, these improvements may arise from detector-plane blurring, finer depth slicing, algorithmic refinements, and fuller convergence achieved through more iterations.

To directly evaluate depth sectioning in a heterogeneous three-dimensional structure, QPty was applied to an experimental 4D-STEM dataset of a freestanding twisted $SrTiO_3$ bilayer,[61] reconstructing a subregion of 400 × 400 scan positions over an approximately $20 \times 20$ $nm^2$ field of view (Fig. 7). Whereas the projected phase image (Fig. 7a) exhibits a periodic moiré superlattice from the overlapping crystals (twisted by 9.58° ± 0.06°), individual slices cleanly decouple the distinct single-crystal lattices of the upper ($z$ = 7 nm) and lower ($z$ = 13 nm) membranes (Fig. 7b). Meanwhile, near the buried interface ($z$ = 10 nm), Regions 1 and 2 show different lateral distributions of moiré-overlap contrast, reflecting nanoscale variations in interfacial contact across the large field of view.

Low-dose performance was further evaluated using experimental datasets from two beam-sensitive materials: the metal–organic framework MOSS-6[18] and zeolite ZSM-5.[17] At an ultralow dose of approximately 100 $e^-/Å^2$, QPty resolved the metal clusters and organic linkers of MOSS-6 with information transfer reaching approximately 2 Å (Fig. 8a, c). For the ZSM-5 dataset acquired at approximately 3,500 $e^-/Å^2$, it recovered both the pore channels and framework, extending information transfer to approximately 80 pm (Fig. 8b, d). Together, these results demonstrate that QPty achieves deep sub-angstrom resolution, subpicometer atomic-position precision, high phase precision, and nanometer-scale depth sectioning, while enabling robust low-dose reconstruction of beam-sensitive specimens.

### 3.4 Robust Correction of Large Scan Distortions

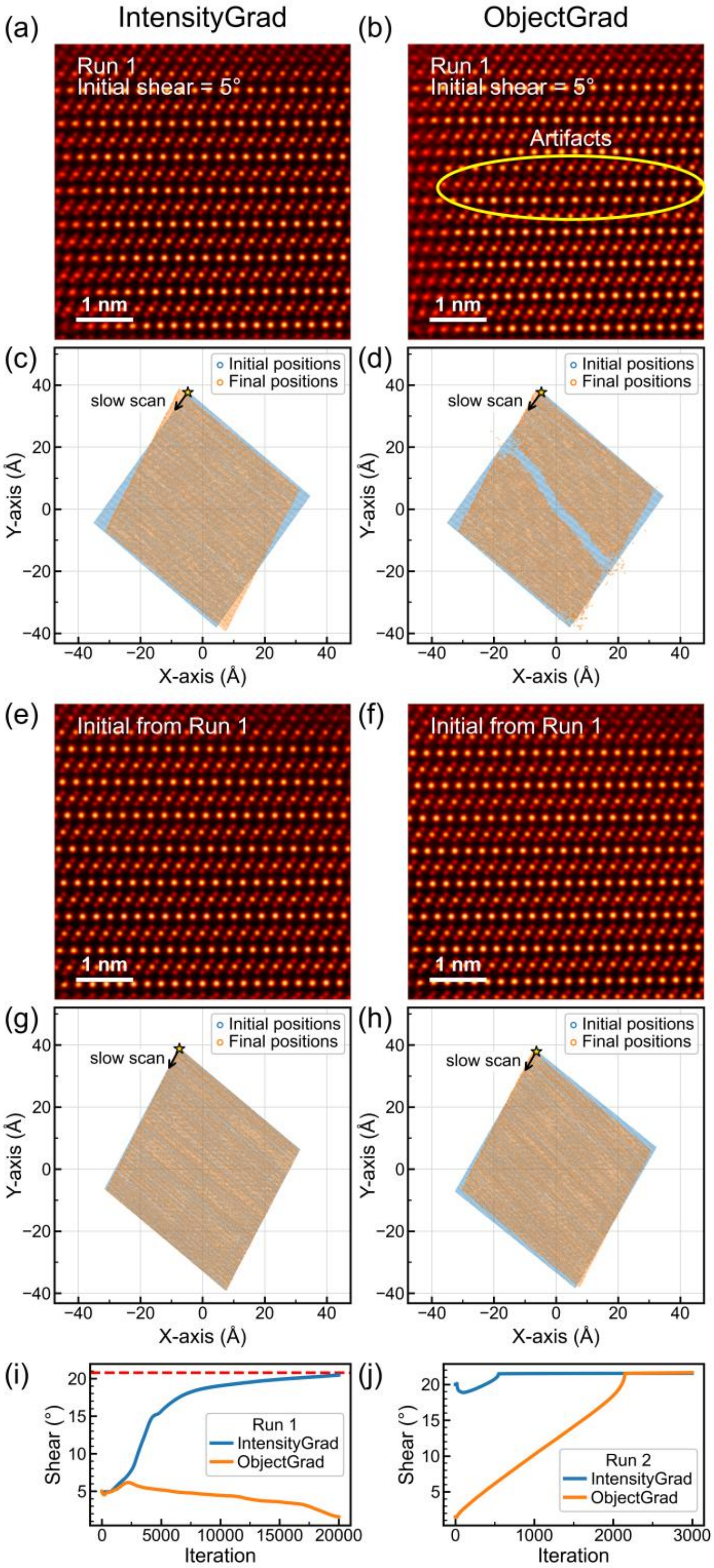

Figure 9. Probe position correction in experimental $PdCoO_2$ data with large scan distortions. In (a–h), the left and right columns show results obtained with the intensityGrad and objectGrad methods, respectively. (a, b) Projected phase images and (c, d) probe position distributions from Run 1 (20,000 iterations), initialized with a global shear of 5°; the yellow ellipse in (b) marks local lattice-tearing artifacts. (e, f) Projected phase images and (g, h) probe position distributions from Run 2 (3,000 iterations), where probe positions were initialized from the global affine parameters of Run 1 and the object and probe were reinitialized. In (c, d, g, h), blue and orange points denote initial and final corrected probe positions, respectively. (i, j) Global shear versus iteration for the intensityGrad (blue) and objectGrad (orange) methods in (i) Run 1 and (j) Run 2. The red dashed line in (i) indicates the manually estimated reference. Both methods recover continuous atomic structures in Run 2, whereas global shear stabilizes in substantially fewer iterations with the intensityGrad method.

The two probe position correction methods in QPty, objectGrad and intensityGrad, were first compared using an experimental $PdCoO_2$ 4D-STEM dataset with severe scan distortions, for which the global shear estimated from the corrected probe positions exceeded 20°. In Run 1 (20,000 iterations), both methods were initialized with a global shear of 5° to partially offset the initial scan-geometry error. Under this initialization, the intensityGrad method recovered ordered atomic arrangements without probe-position discontinuities and drove the global shear to approximately 20.5°, closely matching the manually estimated reference (Fig. 9a, c, i). In contrast, the objectGrad method suffered from a tear across the corrected scan grid and corresponding local phase artifacts, causing its estimated global shear to drift downward to approximately 2° (Fig. 9b, d, i). To further remove residual distortions in Run 2 (3,000 iterations), the probe positions for each method were initialized from the global affine parameters fitted at the end of Run 1, with the object and probe estimates reinitialized. Replacing the locally torn scan positions with a smooth global affine grid and clearing the corrupted object phase allowed the objectGrad method to escape its previous local minimum, enabling both methods to recover continuous atomic lattices (Fig. 9e–h) and converge to a consistent global shear of approximately 21.5°. Nevertheless, the intensityGrad method stabilized within approximately 550 iterations compared with approximately 2,150 iterations for the objectGrad method (Fig. 9j). This faster stabilization confirms that the intensityGrad method had already corrected the dominant global shear distortion during Run 1. The full evolution of the affine transformation parameters across both runs is shown in Fig. S7.

Both methods were further evaluated on simulated $SrTiO_3$ datasets with imposed scan shear from 2° to 12° (Supplementary Note S1 and Fig. S8). At small shear angles (2°–4°), both methods converged accurately; however, at 5° and above, the intensityGrad method maintained a mean position error[48] of ~0.2 Å across the entire shear range, whereas the objectGrad method failed to recover the true scan geometry.

Because the objectGrad method derives position updates directly from the spatial gradients of the current object estimate, strong coupling between local object features and scan positions can bias the shift estimates and trap the reconstruction in erroneous local minima under large scan distortions.[32] In contrast, the intensityGrad method evaluates how the full multislice, mixed-state diffraction intensity responds to probe displacements in reciprocal space rather than relying directly on single-slice object gradients, making it far less susceptible to local object artifacts and substantially more robust under large initial scan distortions. To evaluate the performance of the position correction algorithms, we initialized the probe positions on a regular scan grid without applying the affine transformation that describes the global scan distortion. In practice, this transformation can be estimated from prior knowledge of the 4D dataset or specimen structure.[62]

## 3.5 Fast Reconstruction with Near-Real-Time Feedback

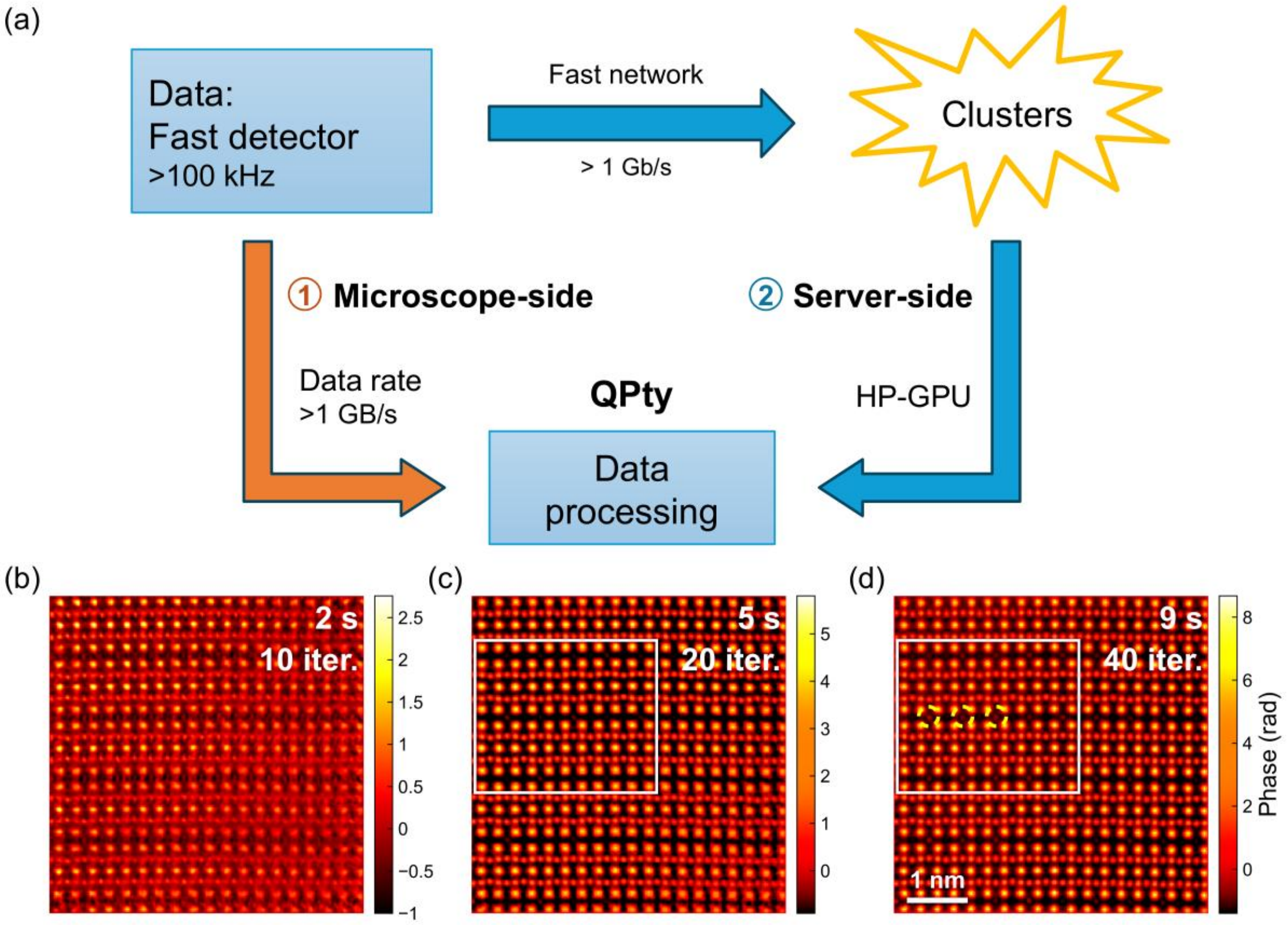

Figure 10. Near-real-time reconstruction workflows and experimental demonstration using QPty. (a) Schematic of microscope-side reconstruction for rapid feedback during 4D-STEM data acquisition and server-side reconstruction on high-performance GPUs (HP-GPUs) after data transfer. (b–d) Projected phase images of $La_2PrNi_2O_{7+\delta}$ after (b) 10, (c) 20, and (d) 40 iterations, corresponding to elapsed times of approximately 2, 5, and 9 s, respectively. Interstitial oxygen becomes clearly visible within the white-boxed region by 5 s (c), with representative interstitial oxygen columns circled in yellow in (d). Reconstruction was performed on an NVIDIA RTX 5090 GPU using a dataset of 100 × 100 diffraction patterns (each with 128 × 128 pixels), 2 probe modes, 10 object slices (each 2 nm thick), and a batch size of 50.

QPty supports both microscope-side reconstruction during experiments to assist data acquisition and server-side reconstruction after data transfer (Fig. 10a). To demonstrate near-real-time feedback, we reconstructed an experimental 4D-STEM dataset from a region of $La_2PrNi_2O_{7+\delta}$ containing interstitial oxygen[14] on an NVIDIA RTX 5090 GPU, recovering atomic-scale structures over a small field of view within seconds.

Figure 10b–d shows projected phase images at successive stages of reconstruction. A preliminary reconstruction was obtained after 10 iterations (approximately 2 s; Fig. 10b), and interstitial oxygen became clearly identifiable after 20 iterations (approximately 5 s; Fig. 10c). After 40 iterations (approximately 9 s), the atomic structure was further sharpened (Fig. 10d). The reconstruction process is shown in Supplementary Video 1.

Beyond rapid visualization, near-real-time reconstruction provides practical feedback during 4D-STEM acquisition. With live reconstructions of the multislice object and probe, operators can rapidly assess specimen quality and acquire data from regions of interest. They can also adjust scan step, beam current, or dwell time to balance image fidelity against electron dose.[63] Such timely feedback is especially critical for beam-sensitive materials, where excessive electron irradiation can induce defect formation,[64] trigger Li extraction in battery cathodes,[65] or drive structural phase transformations in complex oxides.[66] Furthermore, rapid multislice feedback can facilitate in situ experiments by enabling live monitoring of structural evolution during acquisition,[38] while minimizing trial-and-error adjustments and unnecessary beam exposure.

# 4 Discussion

QPty maintains high reconstruction quality and measurement precision while achieving shorter iteration times and a smaller GPU memory footprint across the tested benchmark configurations. These gains make MEP more practical for applications such as in situ experiments, cryogenic imaging, characterization of beam-sensitive materials, and three-dimensional analysis of defects and interfaces.

Several practical trade-offs in the current implementation also merit consideration. Although the intensityGrad method markedly improves robustness under large scan distortions, evaluating intensity derivatives by finite differences requires additional multislice forward propagations, increasing the iteration time by approximately 28%–84% relative to the objectGrad method across the tested datasets (with smaller relative overhead for larger scans) under the current implementation. In practice, the intensityGrad method is preferred when severe drift or scan-geometry distortions are present, whereas the objectGrad method offers higher per-iteration efficiency for datasets with small position errors. In addition, QPty currently targets single-GPU execution, and extending it to multi-GPU parallelization will further accelerate ultra-large 4D-STEM reconstructions.

Although native CUDA C/C++ solvers are traditionally harder to customize than AD-based frameworks, QPty’s modular architecture decouples GPU kernels from the Python layer responsible for data preprocessing and workflow management. AI-assisted coding further streamlines kernel development. Consequently, new initialization schemes, forward-model modules, and physical constraints can be integrated with modest engineering effort. Building on this modular design, further algorithmic extensions can broaden the applicability and robustness of QPty, particularly for datasets with extreme fields of view or ultralow signal-to-noise ratios. First, physics-informed initial parameter estimates can improve convergence reliability and reduce required iterations. For example, direct 4D-STEM methods such as tilt-corrected bright-field (tcBF) and aberration-corrected bright-field (acBF) imaging can provide rapid initial estimates of the object and probe.[21,67] Similarly, scan geometry can be pre-calibrated by uniform affine fitting.[62] Second, for micrometer-scale scans, position-dependent illumination variations can be modeled using orthogonal probe relaxation.[68] Alternatively, the field of view can be divided into subregions with independent local probes via iterative partition reconstruction.[69] Finally, the solver can be extended to support custom non-raster scan trajectories, including spirals, to mitigate flyback drift distortions and tailor the spatiotemporal distribution of electron dose.[70]

In high-throughput studies, manual parameter tuning and result evaluation remain major bottlenecks alongside reconstruction runtime. Building on the high reconstruction speed and Python CLI of QPty, future pipelines can automate hyperparameter selection via Bayesian optimization[71] and integrate multi-agent AI tools to evaluate reconstruction quality and guide parameter refinement.[72] Coupled with physical-consistency checks and appropriate operator oversight, such closed-loop workflows can minimize manual intervention and shorten the turnaround time from data acquisition to experimental feedback. It is also noted that further improvements in convergence speed and accuracy are highly expected with the aid of new-generation AI tools. Ultimately, these advances aim to enable real-time, high-precision reconstruction and establish MEP as a routine imaging technique alongside high-angle annular dark-field (HAADF) STEM.

# 5 Conclusion

We have presented QPty, a CUDA C/C++ software package for efficient and robust mixed-state multislice electron ptychography on consumer-grade GPUs. Benchmarking on a representative $600 \times 600 \times 128 \times 128$ 4D-STEM dataset demonstrated 2.9-fold and 26.7-fold speedups over PtyRAD and fold_slice, respectively, with a GPU memory footprint of only 4.1 GiB. Experimental validations confirmed substantial improvements in lateral information transfer, subpicometer atomic-position precision, and relative phase precision in the $PrScO_3$ dataset, while further demonstrating depth-resolved lattice decoupling in a twisted $SrTiO_3$ bilayer and reliable low-dose reconstructions of beam-sensitive materials. Furthermore, intensity-gradient probe position correction substantially improved convergence robustness under severe experimental scan distortions. QPty achieves high-fidelity, atomic-resolution reconstruction over small fields of view in approximately 5 s, supported by both a scriptable CLI and an interactive web-based GUI. Together, these capabilities advance MEP toward practical near-real-time microscope feedback and routine high-throughput characterization.

## Author contributions

Zhen Chen and Xingke Fu conceived the project and designed the research. Xingke Fu developed the QPty software package, led performance optimization, conducted the benchmark and reconstruction tests, and analyzed the results. Pengcheng Li participated in algorithm discussions, provided experimental 4D-STEM datasets, and assisted with software testing and feedback. Hongbo Han contributed to code performance optimization. Huaicheng Yuan provided experimental 4D-STEM datasets and participated in software testing and feedback. Xingke Fu wrote the original draft of the manuscript, and Zhen Chen supervised the work. All authors reviewed and edited the manuscript.

## Funding and acknowledgments

The authors thank Jan-Chi Yang at National Cheng Kung University for providing the twisted $SrTiO_3$ samples and Pu Yu at Tsinghua University for providing the $PdCoO_2$ samples. We also thank Changsheng Chen at The Hong Kong Polytechnic University for constructive suggestions on QPty, and members of Zhen Chen group (Huan Lei, Shaoxuan Zheng, Zehao Dong, and Xinyue Guo) for suggestions and valuable feedback throughout software development. The publicly available 4D-STEM datasets from the cited studies are also gratefully acknowledged.

This work was supported by the National Natural Science Foundation of China (Grant Nos. 52273227 and 12674032), the Beijing Natural Science Foundation (Grant No. JQ26012), the National Key Research and Development Program of China (MOST) (Grant No. 2023YFA1406400), the open research fund of Suzhou Laboratory (Grant No. SZLAB-1608-2025-TS036), and the China Postdoctoral Science Foundation (Grant No. 2026M793773). The funders had no role in study design, data collection and analysis, decision to publish, or preparation of the manuscript.

## Declaration of competing interests

The authors declare that they have no known competing financial interests or personal relationships that could have appeared to influence the work reported in this paper.

# Supplementary Information

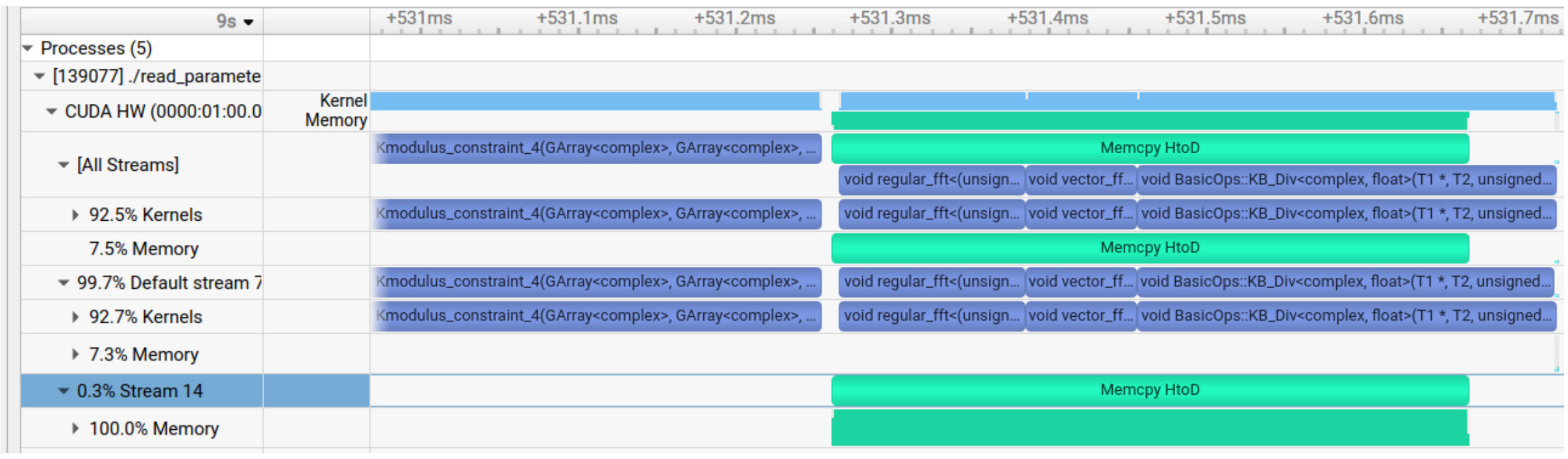

Figure S1. NVIDIA Nsight Systems GPU timeline demonstrating asynchronous overlap between host-to-device memory transfer (Memcpy HtoD, green bar on Stream 14) and reconstruction kernel execution (blue bars on the default stream) in QPty, effectively hiding data-transfer latency.

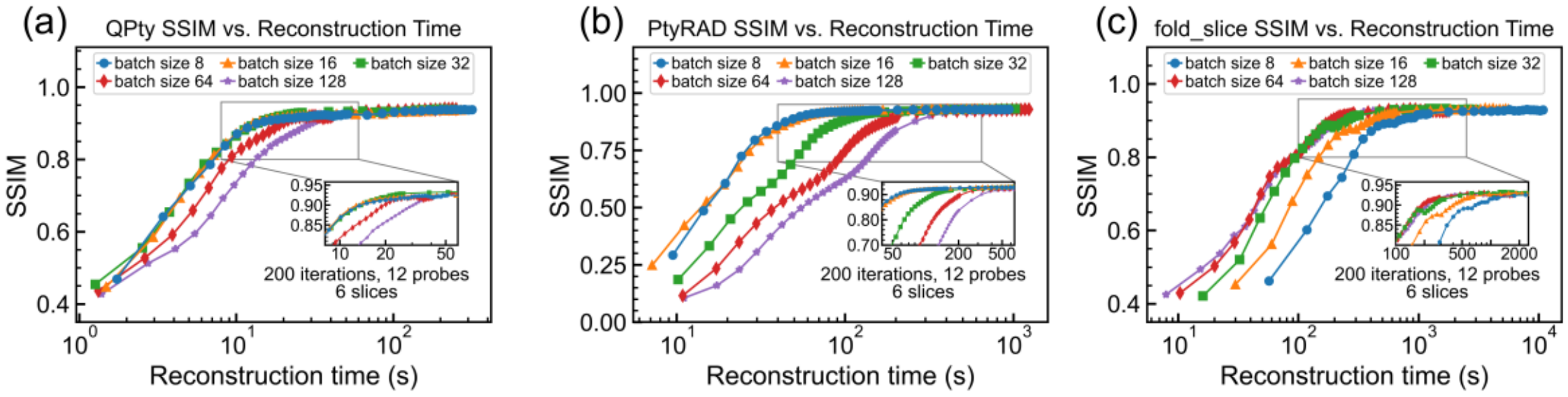

Figure S2. SSIM between reconstructed and ground-truth phase images versus reconstruction time across batch sizes of 8, 16, 32, 64, and 128 for (a) QPty, (b) PtyRAD (v0.1.0b13), and (c) fold_slice, corresponding to the convergence times summarized in Fig. 3b. All reconstructions were performed on the simulated twisted-bilayer $WSe_2$ dataset[8] for 200 iterations using 12 probe modes and 6 object slices on an NVIDIA RTX 4090 GPU.

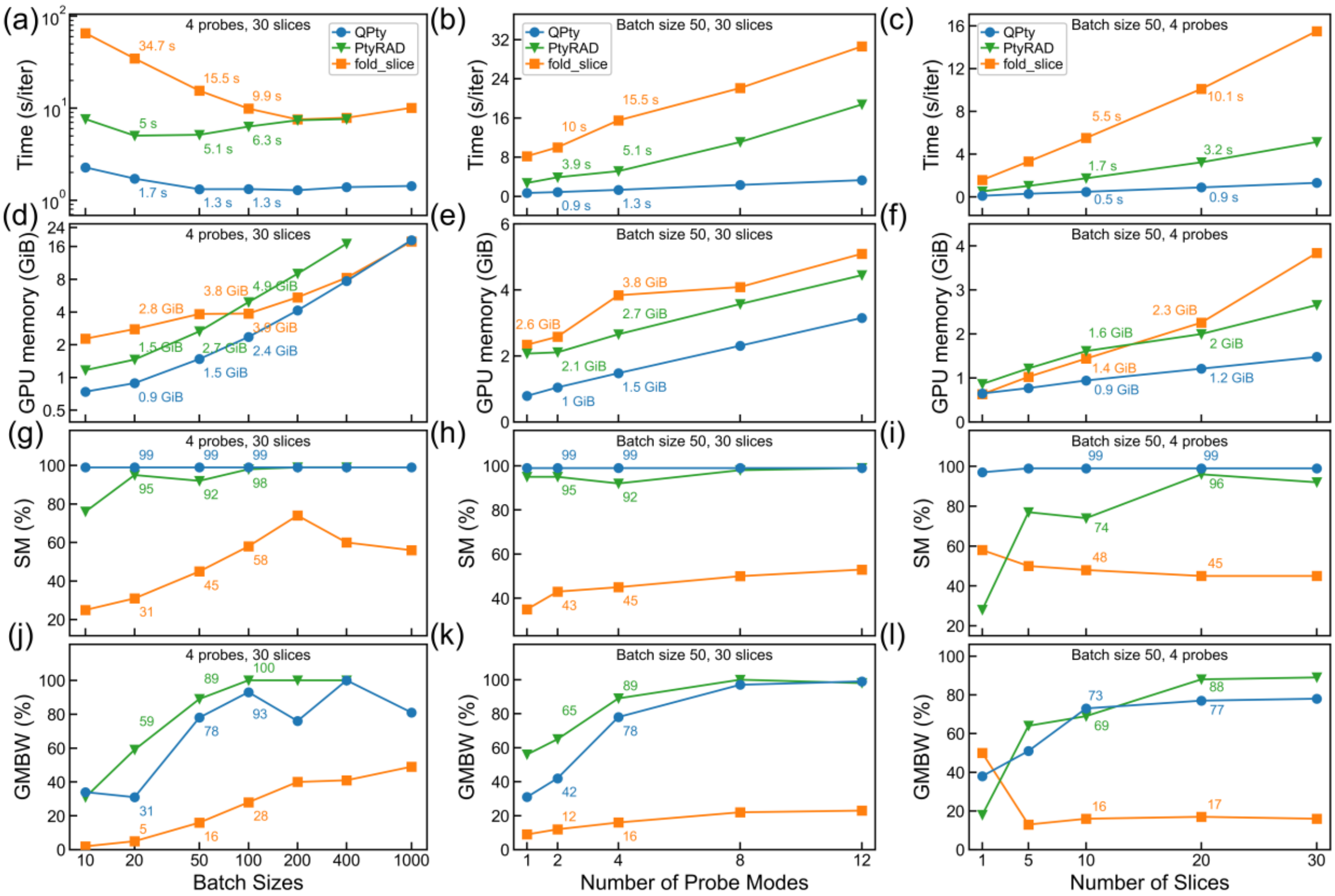

Figure S3. Computational performance and GPU utilization of QPty, PtyRAD (v0.1.0b13), and fold_slice on the 100 × 100 (10,000 probe positions) 4D-STEM dataset, with each diffraction pattern containing 128 × 128 pixels, benchmarked on an NVIDIA RTX 4090 GPU. Rows from top to bottom show (a–c) iteration time, (d–f) GPU memory footprint, (g–i) streaming multiprocessor (SM) utilization, and (j–l) global memory bandwidth (GMBW) utilization as functions of batch size (left column), number of probe modes (middle column), and number of object slices (right column).

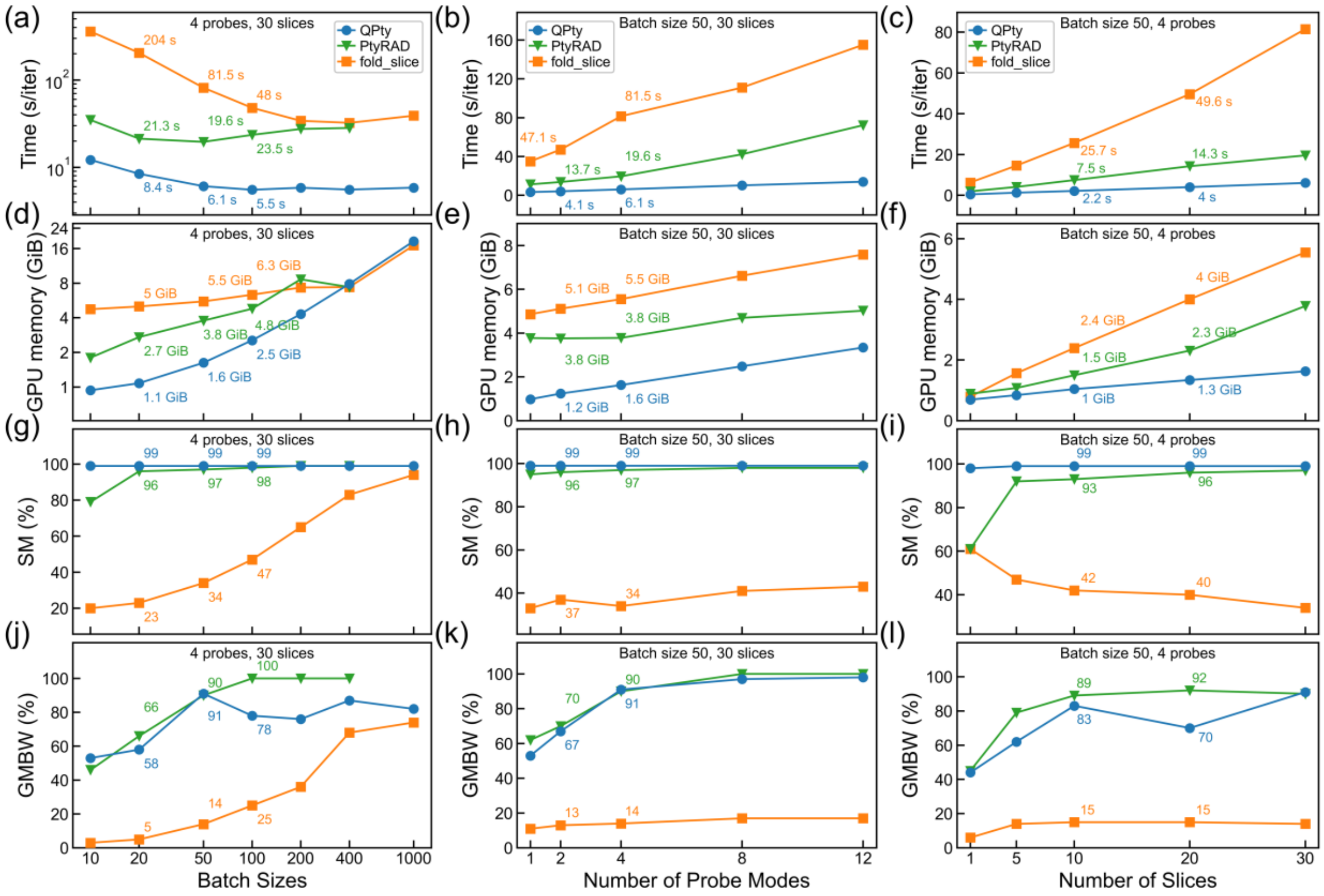

Figure S4. Computational performance and GPU utilization of QPty, PtyRAD (v0.1.0b13), and fold_slice on the 200 × 200 (40,000 probe positions) 4D-STEM dataset, with each diffraction pattern containing 128 × 128 pixels, benchmarked on an NVIDIA RTX 4090 GPU. Rows from top to bottom show (a–c) iteration time, (d–f) GPU memory footprint, (g–i) SM utilization, and (j–l) GMBW utilization as functions of batch size (left column), number of probe modes (middle column), and number of object slices (right column).

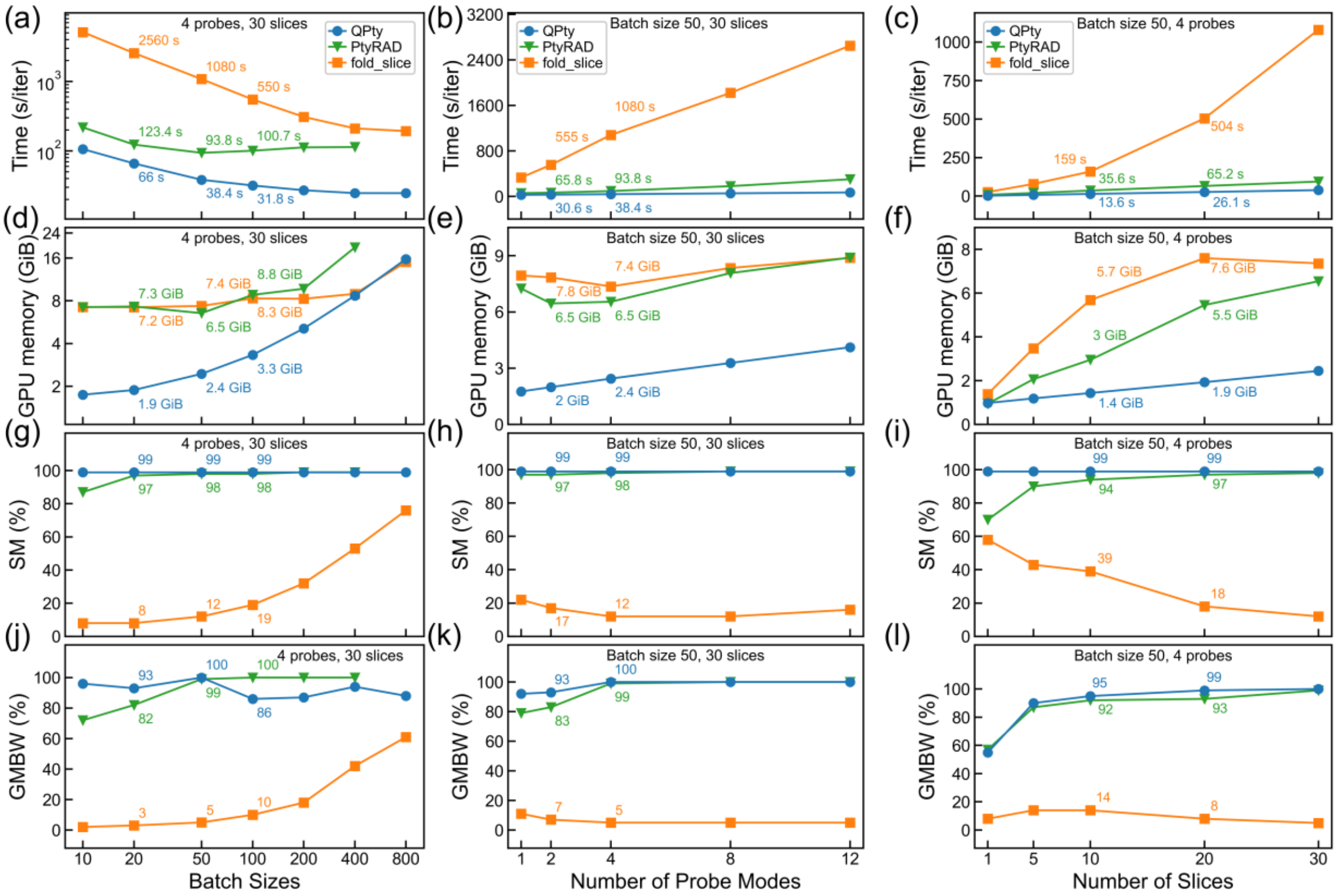

Figure S5. Computational performance and GPU utilization of QPty, PtyRAD (v0.1.0b13), and fold_slice on the 400 × 400 (160,000 probe positions) 4D-STEM dataset, with each diffraction pattern containing 128 × 128 pixels, benchmarked on an NVIDIA RTX 4090 GPU. Rows from top to bottom show (a–c) iteration time, (d–f) GPU memory footprint, (g–i) SM utilization, and (j–l) GMBW utilization as functions of batch size (left column), number of probe modes (middle column), and number of object slices (right column).

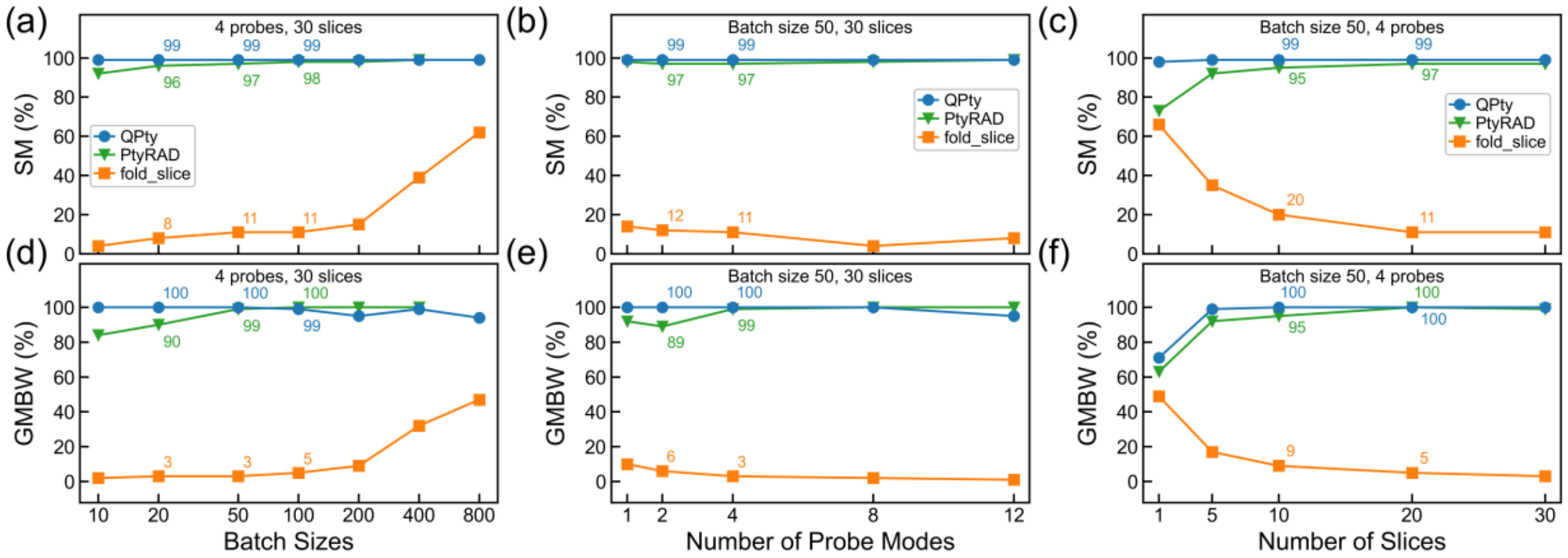

Figure S6. GPU utilization metrics of QPty, PtyRAD (v0.1.0b13), and fold_slice on the 600 × 600 (360,000 probe positions) 4D-STEM dataset, complementing the iteration-time and memory benchmarks in Fig. 4. Top and bottom rows show (a–c) SM utilization and (d–f) GMBW utilization, respectively, as functions of batch size (left column), number of probe modes (middle column), and number of object slices (right column).

Table S1. Depth resolution (FW80M) of Pr, Sc, and O atomic columns at the top and bottom surfaces of $PrScO_3$, estimated from error-function fits to the slice-resolved phase depth profiles in Fig. 6b.

| **Atomic column** | **Top surface (nm)** | **Bottom surface (nm)** |
| --- | --- | --- |
| Pr | 2.3 | 2.2 |
| Sc | 2.0 | 1.9 |
| O | 2.7 | 1.9 |

*Note.* Top and bottom surfaces correspond to the rising and falling edges, respectively, along the depth profiles in Fig. 6b. The larger (more conservative) top-surface values are used in the main text and Table 1.

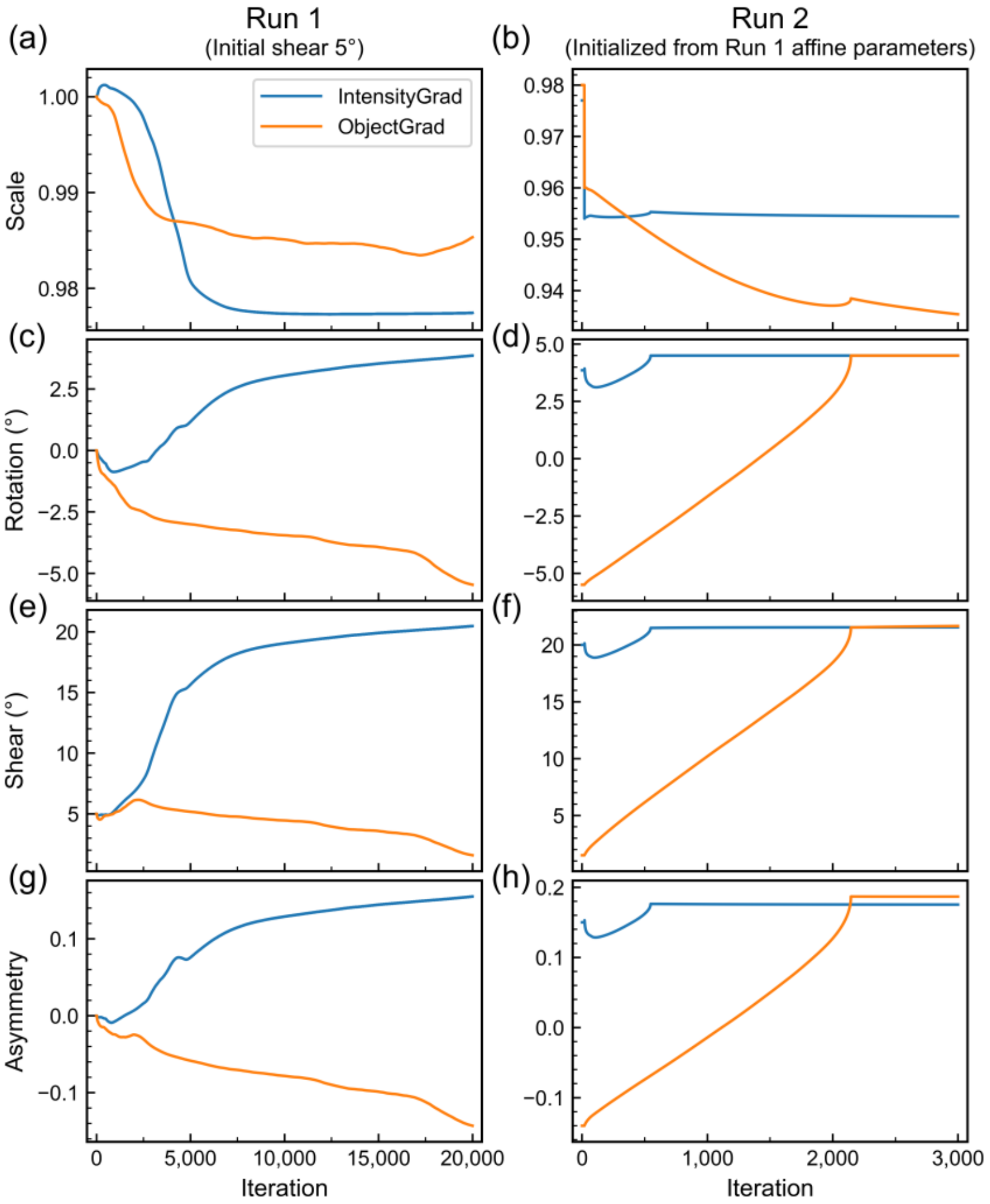

Figure S7. Evolution of scan-grid global affine parameters during probe position correction of the experimental $PdCoO_2$ 4D-STEM dataset using the intensityGrad (blue) and objectGrad (orange) methods, complementing Fig. 9. Left and right columns show results for Run 1 (20,000 iterations, initialized with a global shear of 5°) and Run 2 (3,000 iterations, with probe

positions initialized from the global affine parameters of Run 1 and the object and probe reinitialized), respectively. Rows from top to bottom display (a, b) global scale, (c, d) rotation, (e, f) shear, and (g, h) asymmetry versus iteration.

## Supplementary Note S1. Multislice 4D-STEM Simulation and Position Correction Evaluation

4D-STEM datasets of [001]-oriented $SrTiO_3$ were simulated using the multislice package abTEM.[73] A beam energy of 300 keV and a probe-forming semi-angle of 25 mrad were applied in the simulations. The sample thickness was set to 9.8 nm with a slice thickness of 0.5 Å. A defocus value of −20 nm was used, and 100 × 100 diffraction patterns were generated with a scan step size of 0.5 Å. Scan distortions were introduced by applying global affine shear angles from 2° to 12° (in 1° steps) to the probe position coordinates, together with Gaussian random offsets of 0.37 Å standard deviation along each axis. Each diffraction pattern comprised 121 × 121 pixels at 0.630 mrad/pixel and was zero-padded to 128 × 128 pixels prior to reconstruction. Poisson noise was added to model finite illumination dose conditions at $1 \times 10^5$ $e^-$ per probe position (corresponding to an electron dose of $4 \times 10^5$ $e^-/Å^2$).

For QPty reconstructions, probe positions were initialized from the undistorted 100 × 100 raster grid (0° initial shear), and each dataset was reconstructed for 6,000 iterations using 2 probe modes, 16 object slices (each 1.0 nm thick), and a batch size of 50, with position updates enabled from iteration 15. The mean position error was calculated as follows[48]:

$$\sigma_{\text{pos}} = \sqrt{s_x^2 + s_y^2} \tag{S1}$$

Here, $s_x$ and $s_y$ denote the sample standard deviations of the differences between the reconstructed and ground-truth coordinates along $x$ and $y$.

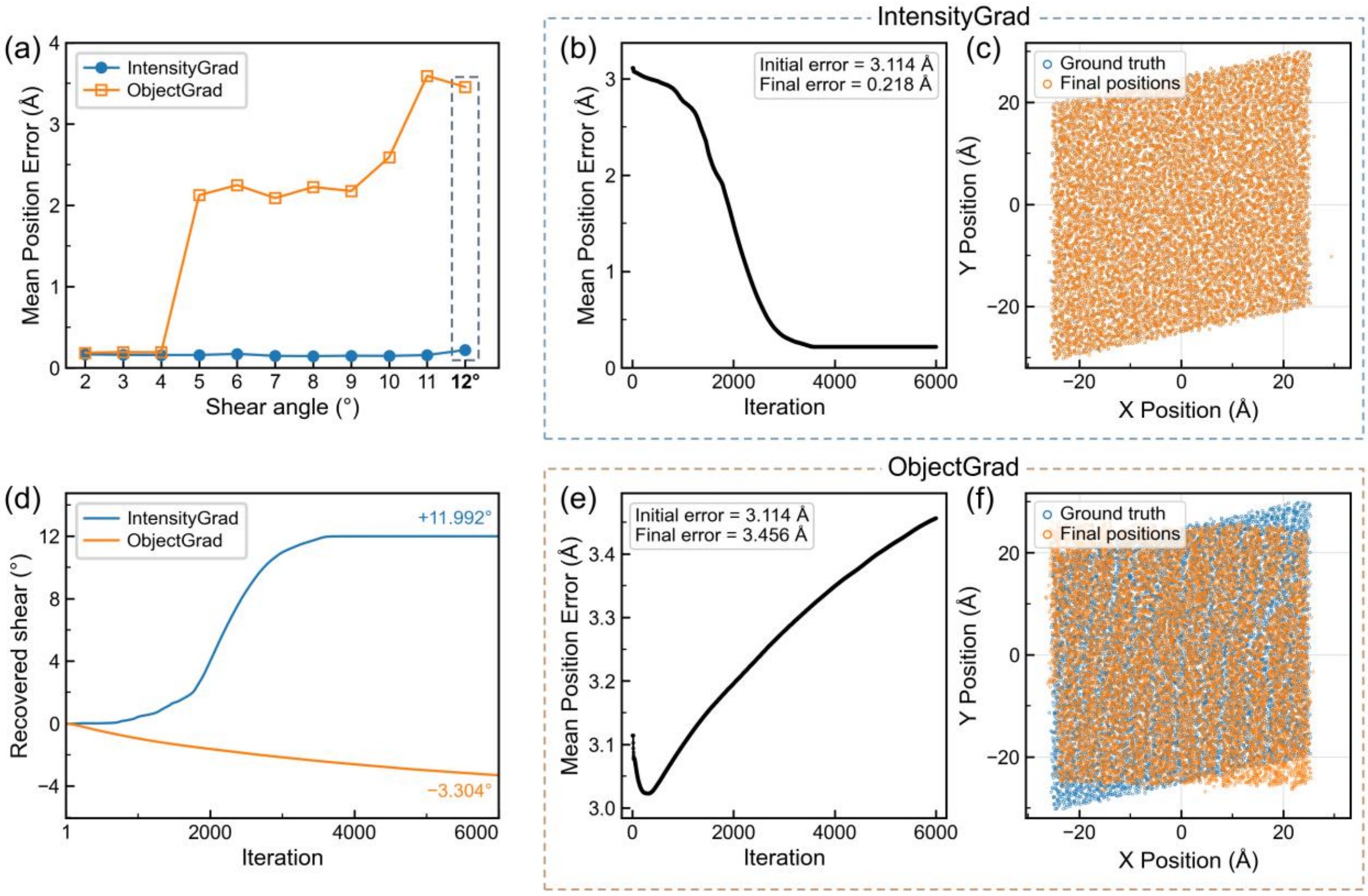

Figure S8. Quantitative evaluation of probe position correction on simulated $SrTiO_3$ 4D-STEM datasets with imposed scan shear. (a) Final mean position error after 6,000 iterations versus imposed shear angle (2°–12°) for the intensityGrad (filled blue circles) and objectGrad (open orange squares) methods; the dashed box marks the 12° shear case detailed in (b–f). (b, c) Reconstruction results with the intensityGrad method at 12° shear, showing (b) mean position error versus iteration (decreasing from 3.114 to 0.218 Å) and (c) final corrected probe positions (orange open circles) overlaid on centroid-aligned ground-truth positions (blue open circles). (d) Recovered global shear angle versus iteration at 12° shear for the intensityGrad (blue, converging to 11.992°) and objectGrad (orange, drifting to −3.304°) methods. (e, f) Corresponding results for the objectGrad method at 12° shear, showing (e) mean position error versus iteration (increasing from 3.114 to 3.456 Å after an initial drop) and (f) final reconstructed probe positions compared with ground-truth positions.

## Supplementary Note S2. Display Processing of 2D FFT Power Spectra

For the 2D FFT power spectra shown in Fig. 6e and Fig. 8c, d, each projected phase image was mean-subtracted and multiplied by a separable 2D Blackman window prior to Fourier transformation to compute the squared-modulus power spectrum $P$. Solely for visual display across a wide dynamic range, $P$ was mapped to normalized display intensity $I_{\mathrm{disp}} \in [0, 1]$ via inverse hyperbolic sine ($\text{arcsinh}$) compression, symmetric percentile clipping, and gamma tone mapping:

$$u = \text{arcsinh}(P/s), \;\; v = \text{clip}\left(\frac{u - u_c}{u_{100-c} - u_c}, 0, 1\right), \;\; I_{\text{disp}} = v^{1/\gamma} \tag{S2}$$

Here, $s$ is the $p$-th percentile of positive power values ($P > 0$), $u_c$ and $u_{100-c}$ denote the $c$-th and $(100 - c)$-th percentiles of $u$, and $\gamma$ is the display gamma parameter. The mapped spectra were rendered with the RdYlBu_r colormap using the parameters listed in Table S2; all spatial-frequency measurements reported in the main text were performed prior to this display mapping.

Table S2. Display parameters for the 2D FFT power spectra in Fig. 6e and Fig. 8c, d.

| **Parameter** | **Fig. 6e ($PrScO_3$)** | **Fig. 8c (MOSS-6)** | **Fig. 8d (ZSM-5)** |
| --- | --- | --- | --- |
| 2D window (mean-subtracted) | Blackman | Blackman | Blackman |
| arcsinh percentile, $p$ (%) | 70 | 70 | 70 |
| Symmetric clipping, $c$ (%) | 1.0 | 0.0 | 0.30 |
| Gamma, $\gamma$ (exponent $1/\gamma$) | 2.00 (0.50) | 0.25 (4.00) | 0.80 (1.25) |
| Colormap | RdYlBu_r | RdYlBu_r | RdYlBu_r |